\documentclass[11pt,letter]{article}

\usepackage{amsmath,amssymb}
\usepackage{amsthm}
\usepackage{graphicx}
\usepackage{float}
\usepackage[margin=1in]{geometry}
\usepackage{booktabs}
\usepackage{pdflscape}
\usepackage{lineno}

\usepackage{booktabs}
\usepackage{multirow}
\usepackage{array}
\usepackage{algorithm}
\usepackage{algpseudocode}
\usepackage{placeins}
\usepackage{natbib}
\usepackage{threeparttable}
\usepackage{threeparttablex}
\usepackage{ltablex}
\usepackage{xcolor}
\usepackage{tikz}
\usepackage{setspace}
\usepackage{authblk}

\date{}

\usetikzlibrary{positioning}
\keepXColumns
\usepackage{subcaption}

\title{Decipher Agent Interactions in Mixed Traffic}
\begin{document}

\author[1]{Lingxiao Zhou}
\author[2]{Di Chen}
\author[1]{Jia Li\footnote{Corresponding author. Email: jia.li1@wsu.edu}}

\affil[1]{\small{Department of Civil and Environmental Engineering, Washington State University}}
\affil[2]{\small{Department of Civil and Environmental Engineering, University of California Davis}}

\maketitle

\begin{abstract}

Recent years witnessed a surge of research interest in mixed traffic flow modeling. Various models were proposed, driven by different real-world needs, empirical observations, or theoretical motivations. Nonetheless, while the research landscape expands rapidly, behavioral mechanisms of existing models and the connection between them are still not clear, leaving the existing research efforts fragmented and incohesive. To clear this barrier, we propose an analytical framework that unifies the mathematical formulation and behavioral interpretation of mixed traffic models and enables structured and theory-grounded comparisons of these models. Core idea of this framework is establishing a new concept of perceived density, which describes effective density experienced by driving agents, and decomposing it into physically interpretable interaction terms. This decomposition leads to an explicit analytical link between microscopic agent behaviors and macroscopic equilibrium relationships. Built on this decomposition, we formulate a set of qualitative rules to define physically and behaviorally meaningful inter-class interaction behaviors. We systematically analyze major models in literature and identify their implicit behavioral assumptions and underlying agent interaction mechanisms. We find common structural limitations shared by existing mixed traffic flow models, while unveiling their connections at both microscopic and macroscopic levels.

\end{abstract}
\section{Introduction}
Transportation systems are increasingly shared by heterogeneous agents, such as human-driven vehicles and autonomous vehicles, and passenger cars and heavy trucks. From both data availability and computation perspectives, macroscopic mixed traffic models are favorable tools towards understanding, modeling, and control of the system. Over the past decades, numerous macroscopic mixed traffic flow models have been proposed, driven by different real-world needs, empirical observations, and theoretical motivations. Based on how they capture agent interactions, existing mixed traffic models can be categorized into two streams.

The first stream extends the classical LWR model to multi-class settings without explicitly considering how agents interact, which we call the descriptive approach. Representative studies such as \citet{wong_multi-class_2002}, \citet{jin_multicommodity_2004}, \citet{ngoduy_multiclass_2007}, and \citet{van_lint_fastlane_2008} formulate multiclass conservation laws in which the equilibrium speed or flow of each class depends on the densities of all classes, thereby generalizing the single-class fundamental diagram to mixed traffic. Subsequent studies further enriched this descriptive paradigm while maintaining its macroscopic structure of conservation laws. For example, \citet{fan_heterogeneous_2015} introduced a creeping regime to capture asymmetric class behavior under congestion, \citet{levin_multiclass_2016} extended the cell transmission model to mixed human-driven and autonomous traffic through class-dependent sending and receiving functions, and \citet{shi_constructing_2021} developed mixed-traffic fundamental diagrams as functions of automated-vehicle penetration rate and headway settings. Collectively, these models represent heterogeneous interactions implicitly through aggregate class-specific speed–density relations, flux functions, or regime definitions.

A parallel stream of models seeks to incorporate heterogeneous interactions explicitly through introducing microscopic behavioral assumptions and spatial organization mechanisms, which we call the behavioral approach. \citet{daganzo_continuum_1997} considered lane accessibility and user equilibrium in a two-lane freeway, leading to the well-known 1-pipe and 2-pipe equilibrium structures. Building on the idea of lateral organization, \citet{logghe_multi-class_2008} further proposed a multi-class kinematic wave model in which a division factor allocates lateral road space among vehicle classes with different fundamental diagrams. \citet{sean_qian_modeling_2017} adopted a similar structure but interpreted the division factor as an interaction mechanism arising from competition for road space. More recently, \citet{li_equilibrium_2022} developed a generalized game-theoretic framework in which macroscopic equilibria emerge from agents' characteristics and strategic interactions in a bargaining game. This framework was empirically verified and computationally extended in \cite{chen_evidence_2025,chen2025self,chen2026estimate}.

Although the above models have substantially advanced the understanding, simulation, and control of mixed traffic flow, they are developed under different theoretical perspectives and modeling assumptions, and often formulated in different mathematical forms. The underlying agent interactions they represent are usually hidden behind macroscopic dynamics and lack a common ground to be assessed and compared, and consequently, the connections between these models are little known. This makes the existing efforts of modeling mixed traffic flow fragmented and incohesive. To solve this problem, an analytical framework that can unify different mixed traffic flow models and explain their agent interactions on a common ground is desired. The missing of such a framework makes it difficult to establish theoretically sound and consistent diagnostic properties and performance indicators to evaluate the physical plausibility, behavioral interpretability, and operational implications of heterogeneous interaction assumptions of different models. 

Our fundamental insight is that a mixed traffic flow model, no matter how it is constructed, encapsulates microscopic interactions in its macroscopic representation, and therefore, the microscopic interactions can be recovered from the macroscopic representation. To elaborate, in descriptive macroscopic models, heterogeneous interactions are implicitly embedded within aggregate speed or flux functions. In contrast, behavioral mixed traffic models explicitly aggregate agent interactions, through exogenous or endogenous mechanisms, such as lane use policies, lateral space allocation rules, or competition between agents. A sound theoretical approach should be able to reconstruct and interpret agent interactions for both types of models in a unified way.

\begin{figure}[t]
  \centering
  \includegraphics[width=0.75\linewidth]{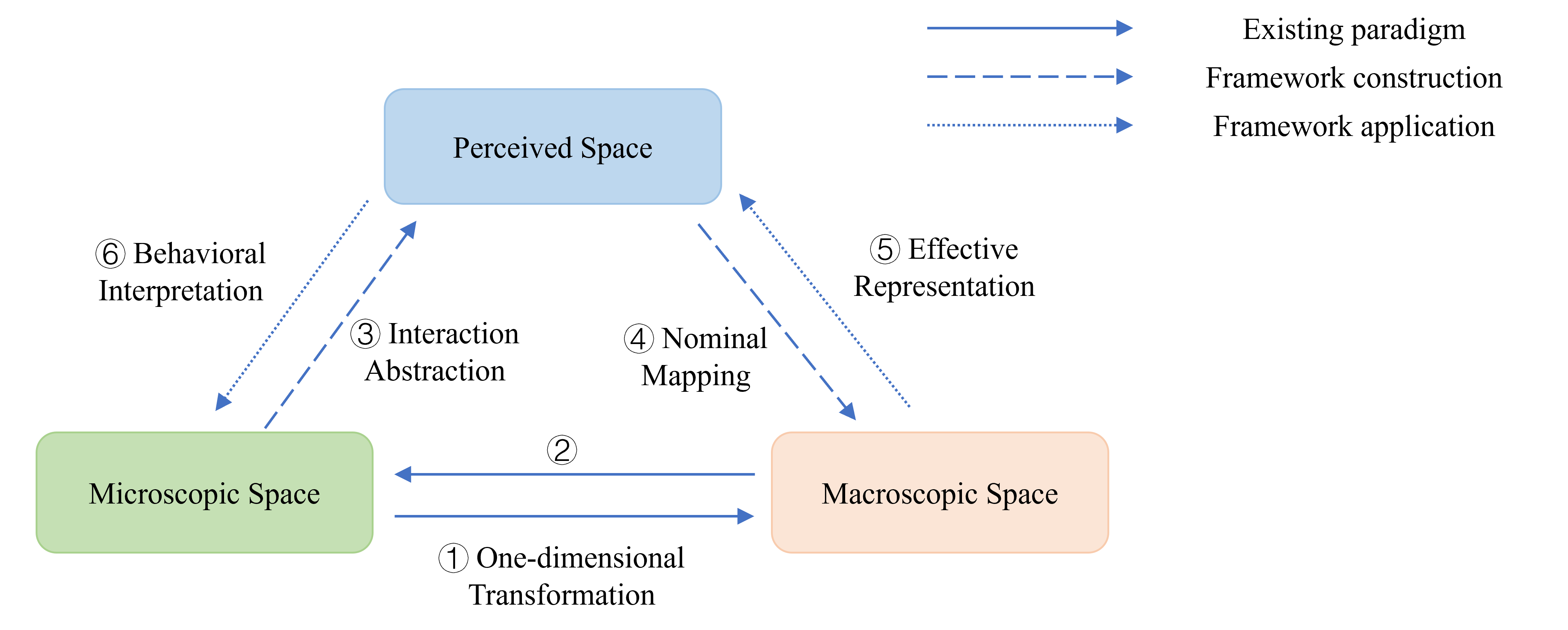}
  \caption{Conceptual illustration of the perceived framework.}
   \label{fig:Introduction.png}
 \end{figure}

With this insight, this paper proposes a unified analytical framework for constructing and interpreting agent interactions from mixed traffic flow models. We illustrate our key conceptual contribution in Fig.~\ref{fig:Introduction.png}. At high level, the proposed framework distinguishes traffic dynamics represented in three complementary spaces. Each directed mapping between two spaces represents a transformation of models. Towards understanding agent interactions in mixed traffic models, we aim to transform models in macroscopic space to microscopic space. We note the literature has established the mapping between the macroscopic and microscopic spaces (solid arrows labeled 1 and 2) employing Lagrangian transformation and hydrodynamic approximation techniques~\citep{jin2016equivalence, leclercq_lagrangian_2007}, respectively for macro-to-micro and micro-to-macro translations, but they exclusively focus on the longitudinal interactions of homogeneous agents. Extending these techniques to mixed traffic flow settings faces a substantial difficulty, due to the more complex interactions between heterogeneous agents, including lane changing and overtaking, which must consider both the longitudinal and lateral dimensions simultaneously. The proposed framework resolves this difficulty by introducing a perceived space, which encodes interactions from the microscopic space (dash-dotted arrow labeled 3) and maps them to the macroscopic space (dash-dotted arrow labeled 4) through the concept of ``perceived density'' and its decomposition, to be detailed in Section~\ref{sec:method}. Once the representation in the perceived space is constructed, it will serve as bridge between the microscopic interaction mechanisms and macroscopic dynamics (dotted arrows labeled 5 and 6). Building upon this abstraction, the proposed framework provides a unified analytical basis for systematically comparing heterogeneous traffic flow models and establishes a set of diagnostic properties together with a performance indicator for evaluating heterogeneous interaction assumptions.

The remainder of this paper is organized as follows. Section~\ref{sec:prelim} reviews the background of mixed traffic flow modeling and heterogeneous interactions. Section~\ref{sec:method} introduces the proposed perceived-space framework, including its underlying intuition, formal definitions, theoretical properties, performance indicator, and microscopic interpretation. Section~\ref{sec:compare} applies the proposed framework to representative mixed traffic flow models and demonstrates its capability for systematic model comparison and behavioral interpretation. Finally, Section~\ref{sec:concl} concludes the paper and discusses future research directions.

\section{Preliminaries}\label{sec:prelim}

This section briefly reviews two equilibrium configurations in heterogeneous traffic flow, commonly referred to as the 1-pipe and 2-pipe regimes. These concepts originate from behavior-based mixed traffic models and provide a useful reference for characterizing macroscopic speed bounds under different spatial organizations of heterogeneous agents. The results summarized here are not new; they are included solely to establish notation and to support the performance indicator introduced in Section~\ref{sec:theoretical-properties}.

\subsection{1-pipe and 2-pipe configurations}

Consider a mixed traffic stream consisting of two vehicle classes with densities$(\rho_1,\rho_2)$. The 1-pipe configuration refers to the fully mixed regime, in which all vehicle classesshare the same effective road space and move at a common equilibrium speed. In this regime, lateral separation between classes is absent, and inter-class interactions are maximized. The resulting equilibrium speed is denoted by $u_{\text{1-pipe}}(\rho_1,\rho_2)$.

In contrast, the 2-pipe configuration corresponds to a spatially separated regime, in which different vehicle classes occupy disjoint portions of the available road space.
Each class then operates, at least partially, as an independent traffic stream with reduced inter-class interference. The resulting equilibrium speeds are class-specific and collectively yield a higher system throughput in light traffic conditions. We denote the corresponding upper-bound speed by $u_{\text{2-pipe}}(\rho_1,\rho_2)$.

\subsection{Speed ordering in 2-pipe regime}

A key result established in the previous study \citep{li_equilibrium_2022} is that, when traffic densities lie in the regime where a 2-pipe configuration is feasible, the equilibrium speed of mixed traffic depends critically on how heterogeneous agents are spatially distributed. Specifically, the fully mixed 1-pipe configuration yields the lowest equilibrium speed, while the spatially separated 2-pipe configuration attains the highest possible speed:

\begin{equation}
u_{\text{1-pipe}}(\rho_1,\rho_2)
\;\le\;
u(\rho_1,\rho_2)
\;\le\;
u_{\text{2-pipe}}(\rho_1,\rho_2).
\end{equation}

This ordering reflects the fact that inter-class interactions act as an effective source of congestion. When heterogeneous vehicles are forced to share road space, interaction-induced frictions reduce the achievable speed. Conversely, separating vehicle classes mitigates such interactions and improves traffic performance.

This observation motivates the performance indicator proposed in the next section, which evaluates how efficiently a given mixed traffic state exploits the available road space relative to these two canonical bounds.

\section{Methodology}\label{sec:method}
\subsection{Intuition}

\begin{figure}[t]
  \centering
  \includegraphics[width=\linewidth]{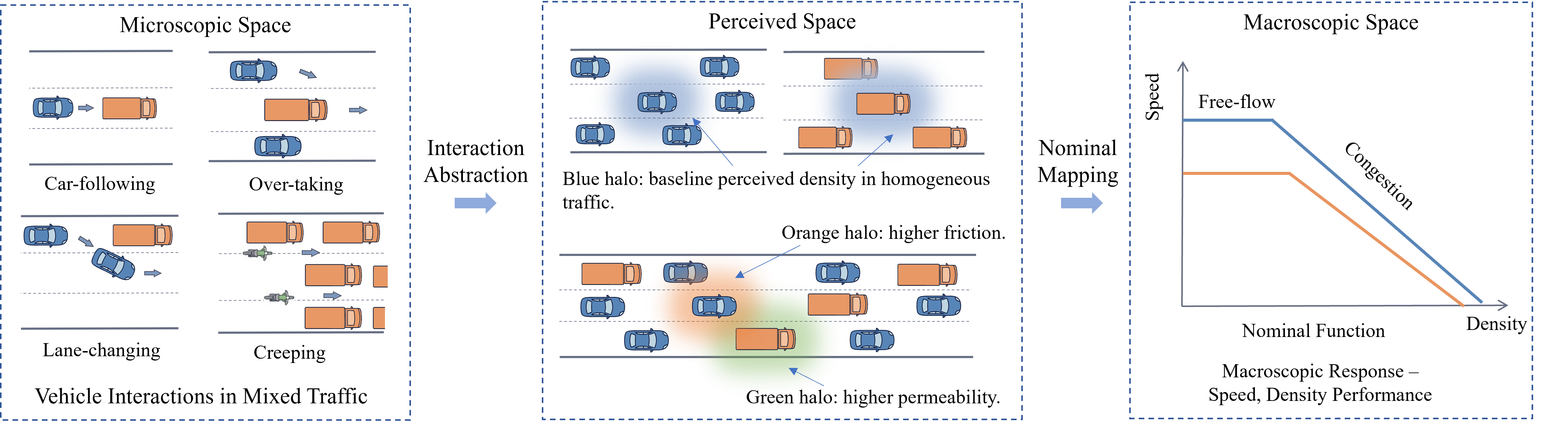}
  \caption{Intuition of the perceived dimension.}
   \label{fig:Intuition.png}
 \end{figure}

To facilitate a deeper understanding of the proposed framework before introducing its mathematical formulation, we first present the key intuition, as illustrated in Fig.~\ref{fig:Intuition.png}.

Traffic systems are typically described at two distinct levels. At the microscopic level, traffic dynamics are governed by heterogeneous vehicle interactions, such as car-following, overtaking, lane-changing, and creeping.
At the macroscopic level, traffic is characterized by aggregate relationships between speed, flow, and density. However, in mixed traffic, these two levels are not directly compatible. The same physical density may lead to different behavioral responses depending on the surrounding interactions. This discrepancy suggests that physical density alone is insufficient to explain macroscopic traffic performance in heterogeneous environments.

To bridge this gap, we introduce an intermediate perceived dimension, which captures how vehicles experience traffic conditions through interactions.
Rather than responding directly to physical density, we posit that an agent’s speed is determined by its perceived density. This idea can be illustrated by a simple thought experiment.
Consider a passenger car following a small motorcycle versus following a heavy-duty truck.
Even if the physical spacing is identical, the resulting driving behavior may differ significantly due to variations in visibility, safety considerations, and maneuverability.
This indicates that traffic dynamics are governed not by “how many vehicles are present,” but by “how congested the traffic feels.”

We further interpret perceived density as the result of two competing interaction effects: friction and permeability. Friction represents the impedance effect caused by surrounding vehicles.
When a vehicle is constrained by slower or less maneuverable traffic, its effective freedom of motion is reduced, leading to an increase in perceived density.
This captures both longitudinal and lateral interference that effectively “thickens” the traffic stream.Permeability, in contrast, represents the ability of a vehicle to exploit spatial opportunities and bypass obstructions.
For example, agile vehicles or those capable of lane-changing can partially avoid congestion, resulting in a lower perceived density than the physical density would suggest.
This effect reflects the “porosity” of traffic.

This decomposition provides a physically interpretable representation of heterogeneous interactions and establishes a structured link between microscopic behavior and macroscopic response.
Under this perspective, different mixed traffic models can be viewed as making different implicit assumptions about how friction and permeability depend on the traffic state. In this sense, the perceived dimension serves as a unifying lens that translates diverse modeling assumptions into a common representation. Building on this intuition, we next formalize the notion of perceived density and its decomposition, and derive a set of qualitative properties that any physically meaningful mixed traffic model should satisfy.

\subsection{Definition}
We consider a mixed traffic stream consisting of two heterogeneous vehicle classes, indexed by \( i \in \{1,2\} \), with macroscopic densities \( \rho_i \) and class-level mean speeds \( u_i \). For notational convenience, we denote by \( j \) the index of the other vehicle class, i.e., \( j \neq i \). Rather than proposing a specific traffic flow model, the objective of this section is to establish a unified formulation that explicitly characterizes how inter-class interactions are reflected in macroscopic speed--density relations.

\paragraph{Definition 1 (Perceived density).}
Central to this formulation is the concept of perceived density, which serves as the unique interface through which microscopic interactions influence macroscopic traffic behavior.
Drivers do not respond directly to physical vehicle density, but rather to an effective level of congestion perceived from surrounding traffic. Accordingly, we assume that the observed equilibrium speed of each vehicle class is generated through a nominal speed--density response evaluated at its perceived density:
\begin{equation}
u_{i}^{\mathrm{obs}}
=
u_i^{\mathrm{nom}}\!\left(\rho_i^{\mathrm{per}}\right),
\label{eq:nominal_speed}
\end{equation}
where \( u_i^{\mathrm{obs}} \) is the observed speed. \( \rho_i^{\mathrm{per}} \) is the perceived density. \( u_i^{\mathrm{nom}}(\cdot) \) is a monotonically decreasing function, referred to as the nominal speed--density relationship of class~\( i \).

Equation~\eqref{eq:nominal_speed} implicitly defines the perceived density associated with the observed speed. Equivalently, any macroscopic speed relation of the form \( u_i^{\mathrm{obs}} = U_i(\rho_i,\rho_j) \) can be interpreted as arising from a single perceived density through the nominal function \( u_i^{\mathrm{nom}}(\cdot) \). In this sense, perceived density provides a unifying state variable that subsumes heterogeneous interaction effects embedded in the macroscopic speed function \( U_i(\rho_i,\rho_j) \).

\paragraph{Definition 2 (Friction).} We first express the perceived density of class~\( i \) as the sum of its physical density and an additional interaction-induced term:
\begin{equation}
\rho_i^{\mathrm{per}} = \rho_i + \rho_{ji}^{\mathrm{fric}}, \qquad i \neq j ,
\label{eq:friction_decomposition}
\end{equation}
where \( \rho_{ji}^{\mathrm{fric}} \) denotes the friction density exerted by class~\( j \) on class~\( i \).

The friction density represents the effective obstruction imposed by vehicles of the other class through longitudinal interference, spatial occupation, and limited maneuverability. In this representation, inter-class interaction is interpreted as an additive contribution to the perceived congestion experienced by class~\( i \).

\paragraph{Definition 3 (Permeability).} While friction captures obstruction effects, interaction may also reduce effective congestion through passing, bypassing, or spatial reorganization of traffic. To explicitly represent such mechanisms, we introduce the permeable density \( \rho_{ji}^{\mathrm{perm}} \) and rewrite the perceived density as
\begin{equation}
\rho_i^{\mathrm{per}} = \rho_i + \rho_j - \rho_{ji}^{\mathrm{perm}}, \qquad i \neq j .
\label{eq:permeability_decomposition}
\end{equation}

Combining \eqref{eq:friction_decomposition} and \eqref{eq:permeability_decomposition} yields the equivalent relation
\begin{equation}
\rho_{ji}^{\mathrm{fric}} = \rho_j - \rho_{ji}^{\mathrm{perm}} .
\label{eq:fric_perm_relation}
\end{equation}

The permeable density quantifies the extent to which inter-class interaction alleviates perceived congestion.
A positive value of \( \rho_{ji}^{\mathrm{perm}} \) indicates that class~\( i \) vehicles can partially bypass or overtake class~\( j \) vehicles, thereby mitigating the obstruction imposed by their physical presence. Conversely, a negative value corresponds to suppressed passing opportunities and amplified interaction effects.

Importantly, permeability is a directional and class-specific quantity. The index ordering in \( \rho_{ji}^{\mathrm{perm}} \) explicitly reflects the asymmetry of inter-class interactions, allowing one class to benefit from passing opportunities while the other experiences increased obstruction.

\subsection{Properties}
\label{sec:theoretical-properties}
\paragraph{Property 1 (Monotonicity of perceived density).}
The perceived densities of both vehicle classes increase with respect to increases in their own densities as well as the densities of the other class:
\begin{equation}
\frac{\partial \rho_i^{\mathrm{per}}}{\partial \rho_i} > 0, \quad
\frac{\partial \rho_i^{\mathrm{per}}}{\partial \rho_j} > 0, \quad
\frac{\partial \rho_j^{\mathrm{per}}}{\partial \rho_i} > 0, \quad
\frac{\partial \rho_j^{\mathrm{per}}}{\partial \rho_j} > 0 .
\end{equation}

\textbf{Explanation.}
This property reflects the intuitive fact that increasing traffic density, regardless of vehicle class, leads to higher perceived congestion levels for all vehicles in the system.
\paragraph{Corollary 1.}
An increase in the density of one vehicle class leads to an increase in the friction exerted by that class on the other:
\begin{equation}
\frac{\partial \rho_{ji}^{\mathrm{fric}}}{\partial \rho_j} > 0,
\qquad
\frac{\partial \rho_{ij}^{\mathrm{fric}}}{\partial \rho_i} > 0 .
\end{equation}

\textbf{Proof.}
By definition of the perceived density,
\begin{equation}
\rho_i^{\mathrm{per}} = \rho_i + \rho_{ji}^{\mathrm{fric}}, \qquad
\rho_j^{\mathrm{per}} = \rho_j + \rho_{ij}^{\mathrm{fric}} .
\end{equation}
Taking partial derivatives with respect to the cross-class densities yields
\begin{equation}
\frac{\partial \rho_i^{\mathrm{per}}}{\partial \rho_j}
=
\frac{\partial \rho_{ji}^{\mathrm{fric}}}{\partial \rho_j},
\qquad
\frac{\partial \rho_j^{\mathrm{per}}}{\partial \rho_i}
=
\frac{\partial \rho_{ij}^{\mathrm{fric}}}{\partial \rho_i}.
\end{equation}
The result follows directly from Property~1, which requires both partial derivatives of the perceived densities with respect to cross-class densities to be strictly positive.

\textbf{Explanation.}
This result formalizes the intuitive notion that a higher presence of one vehicle class intensifies its interaction and obstruction effects on the other class, thereby increasing the cross-class friction experienced by individual vehicles.

\paragraph{Property 2 (Perception consistency).}
If one vehicle class perceives the other class as occupying more effective road space than its actual density, then the opposite perception must be correspondingly reduced. This mutual consistency requires that the perceived densities satisfy
\begin{equation}
(\rho_i^{\mathrm{per}} - \rho_{\mathrm{total}})
(\rho_j^{\mathrm{per}} - \rho_{\mathrm{total}}) < 0,
\end{equation}
where $\rho_{\mathrm{total}} = \rho_i + \rho_j$.

\textbf{Explanation.}
This property enforces consistency in relative perception across vehicle classes. For example, if cars perceive trucks as effectively larger or more obstructive than their actual presence, then trucks must perceive cars as relatively smaller, and vice versa. It is physically implausible for both classes to simultaneously perceive the other as occupying more road space than reality. Equivalently, this condition can be expressed in terms of permeable densities as
\begin{equation}
\rho_{ij}^{\mathrm{perm}} \, \rho_{ji}^{\mathrm{perm}} < 0,
\end{equation}
which enforces opposite signs of cross-class permeability.

\paragraph{Corollary 2.}
Under Property~2, if two vehicle classes are heterogeneous and interact asymmetrically, then the permeable density between them must be nonzero. Specifically,
\begin{equation}
\rho_{ij}^{\mathrm{perm}} =
\begin{cases}
0, & \text{if } i = j, \\[6pt]
\neq 0, & \text{if } i \neq j \text{ and cross-class interaction exists}.
\end{cases}
\end{equation}

\textbf{Proof.}
For homogeneous traffic with $i=j$, there is no distinction between vehicle classes and no cross-class perception, which implies $\rho_{ij}^{\mathrm{perm}} \equiv 0$ by construction.

For heterogeneous traffic with $i \neq j$, suppose by contradiction that $\rho_{ij}^{\mathrm{perm}} = \rho_{ji}^{\mathrm{perm}} = 0$. Then both classes perceive the total density identically as $\rho_i^{\mathrm{per}} = \rho_j^{\mathrm{per}} = \rho_{\mathrm{total}}$, which violates Property~2 requiring
\begin{equation}
(\rho_i^{\mathrm{per}} - \rho_{\mathrm{total}})
(\rho_j^{\mathrm{per}} - \rho_{\mathrm{total}}) < 0.
\end{equation}
Therefore, at least one of the permeable densities must be nonzero, and $\rho_{ij}^{\mathrm{perm}} \neq 0$ for $i \neq j$.

\textbf{Explanation.}
This corollary shows that permeability is an inherently heterogeneous phenomenon. Homogeneous traffic models implicitly assume $\rho_{ij}^{\mathrm{perm}} = 0$ and therefore cannot represent asymmetric perception or overtaking behavior between distinct vehicle classes.

\paragraph{Property 3 (Bounds and directional consistency of conversion coefficients).}
The derivative $\partial \rho_{ij}^{\mathrm{fric}} / \partial \rho_i$ represents the conversion coefficient that maps a marginal increase of class-$i$ density into equivalent class-$j$ vehicles. 
For any pair of vehicle classes $(i,j)$, the conversion coefficients must satisfy

\begin{equation}
\left(
\frac{\partial \rho_{ij}^{\mathrm{fric}}}{\partial \rho_i}-1
\right)
\left(
\frac{\partial \rho_{ji}^{\mathrm{fric}}}{\partial \rho_j}-1
\right)
<0,
\end{equation}

This condition ensures that if class-$i$ vehicles are perceived as less obstructive than class-$j$ vehicles, the reverse conversion reflects a stronger obstruction effect.

\textbf{Explanation.}
The interpretation of $\partial \rho_{ij}^{\mathrm{fric}} / \partial \rho_i$ as a conversion coefficient follows from a first-order expansion. These bounds ensure physical interpretability of the conversion process and prevent unrealistic
amplification or disappearance of vehicle mass in perception.
\begin{align}
\Delta \rho_j^{\mathrm{per}} \approx \frac{\partial \rho_j^{\mathrm{per}}}{\partial \rho_i} \Delta \rho_i = \frac{\partial \rho_{ij}^{\mathrm{fric}}}{\partial \rho_i} \Delta \rho_i
\end{align}
Therefore, $\partial \rho_{ij}^{\mathrm{fric}} / \partial \rho_i$ quantifies how one additional unit of class-$i$ density is converted into equivalent perceived density for class~$j$.

Allowing this coefficient to switch between the regimes $(0,1)$ and $(1,\infty)$ across traffic states would imply that the same vehicle class is sometimes perceived as less obstructive and sometimes as more obstructive than the reference class,
which lacks a consistent physical interpretation. The above conditions thus ensure a stable and physically meaningful notion of cross-class equivalence.

\paragraph{Corollary 3.}
Under Property~3, for any pair of distinct vehicle classes $(i,j)$ with $i \neq j$, the permeable density $\rho_{ij}^{\mathrm{perm}}$ measures the permeability of class $j$ relative to class $i$, i.e., the ease with which class-$j$ vehicles can pass or overtake class-$i$ vehicles. Consequently, its response to changes in the density of the impeding class $i$ must be directionally consistent with its sign:
\begin{equation}
\operatorname{sign}\!\left(
\frac{\partial \rho_{ij}^{\mathrm{perm}}}{\partial \rho_i}
\right)
=
\operatorname{sign}\!\left(
\rho_{ij}^{\mathrm{perm}}
\right),
\end{equation}
An analogous condition holds for $\rho_{ji}^{\mathrm{perm}}$ with respect to $\rho_j$.

\textbf{Proof.}
By definition of the permeable density,
\begin{equation}
\rho_{ij}^{\mathrm{perm}} = \rho_i - \rho_{ij}^{\mathrm{fric}},
\qquad
\frac{\partial \rho_{ij}^{\mathrm{perm}}}{\partial \rho_i}
=
1 - \frac{\partial \rho_{ij}^{\mathrm{fric}}}{\partial \rho_i}.
\end{equation}

Under Property~3, the frictional conversion coefficient satisfies either
$0<\partial \rho_{ij}^{\mathrm{fric}}/\partial \rho_i<1$ or
$\partial \rho_{ij}^{\mathrm{fric}}/\partial \rho_i>1$.
Hence
\begin{equation}
\frac{\partial \rho_{ij}^{\mathrm{perm}}}{\partial \rho_i}>0
\quad \text{if} \quad
0<\frac{\partial \rho_{ij}^{\mathrm{fric}}}{\partial \rho_i}<1,
\end{equation}
and
\begin{equation}
\frac{\partial \rho_{ij}^{\mathrm{perm}}}{\partial \rho_i}<0
\quad \text{if} \quad
\frac{\partial \rho_{ij}^{\mathrm{fric}}}{\partial \rho_i}>1 .
\end{equation}
Because $\rho_{ij}^{\mathrm{perm}}$ measures the permeability advantage of class $j$ relative to class $i$, its sign reflects whether frictional conversion is diluted or amplified. Hence, the derivative $\partial \rho_{ij}^{\mathrm{perm}}/\partial \rho_i$ must have the same sign as $\rho_{ij}^{\mathrm{perm}}$, which completes the proof.

\textbf{Explanation.}
When $\rho_{ij}^{\mathrm{perm}} > 0$, class-$j$ vehicles have effective passing opportunities relative to class $i$. An increase in the density of the impeding class $i$ should reinforce the same directional effect encoded by $\rho_{ij}^{\mathrm{perm}}$, for example by enlarging the perceived imbalance or creating more exploitable gaps, and therefore $\partial \rho_{ij}^{\mathrm{perm}}/\partial \rho_i > 0$. Conversely, when $\rho_{ij}^{\mathrm{perm}} < 0$, permeability from class $j$ relative to class $i$ is suppressed, and increasing $\rho_i$ further suppresses such opportunities, leading to $\partial \rho_{ij}^{\mathrm{perm}}/\partial \rho_i < 0$.

\subsection{Performance Indicator}

When $\rho_i$ and $\rho_j$ are fixed, the perceived density depends on how the two vehicle classes are distributed across the available road space and therefore admits both an upper and a lower bound. According to Li et al., in low-density regimes, the 1-pipe configuration corresponds to the lower bound of speed, whereas the 2-pipe configuration represents the upper bound.

For class~$i$, if class~$j$ occupies only its minimum required road share, the remaining road space is fully allocated to class~$i$, yielding the minimum perceived density for class~$i$. Conversely, when both classes are fully mixed, as in the 1-pipe configuration, the perceived density reaches its maximum. These bounds can be expressed as
\begin{align}
\frac{\rho_i}{1 - p_j^*}
\;\le\;
\rho_i^{\mathrm{per}}
\;\le\;
u_i^{-1}\!\bigl( u_{\text{1-pipe}}(\rho_i, \rho_j) \bigr) .
\end{align}

Based on these bounds, we define the effective density ratio as
\begin{align}
\rho_{\mathrm{eff}}
=
\frac{\displaystyle \frac{\rho_1}{1 - p_2^*}}{\rho_1^{\mathrm{per}}}
\;\le\; 1 ,
\end{align}
which quantifies how efficiently the perceived density approaches its theoretical lower bound.

The minimum road share $p_2^*$ required by class~2 is given by
\begin{align}
p_2^*
=
\min \Bigl\{
p \;:\;
u_2\!\Bigl(\frac{\rho_2}{p}\Bigr)
\;\ge\;
u_{\text{1-pipe}}(\rho_1, \rho_2)
\Bigr\}.
\end{align}

This performance indicator is applicable only to models that (i) admit a two-pipe regime and (ii) endogenously represent roadway resource sharing between classes, i.e., the portion of roadway resources available to class $m$ (denoted by $p_m$) is state-dependent or determined by model equilibrium/constraints rather than being fixed exogenously. For two-pipe models with fixed class-specific allocations, Property~4 is considered not applicable.

\subsection{Microscopic Interpretation}

Consider a mixed traffic stream on a road segment of length $L$, consisting of two vehicle classes, denoted as class $i$ and class $j$ ($i \neq j$). Their flows, densities, and mean speeds are given by $(q_i, q_j)$, $(\rho_i, \rho_j)$, and $(u_i, u_j)$, respectively. 

\begin{figure}[t]
  \centering
  \includegraphics[width=0.75\linewidth]{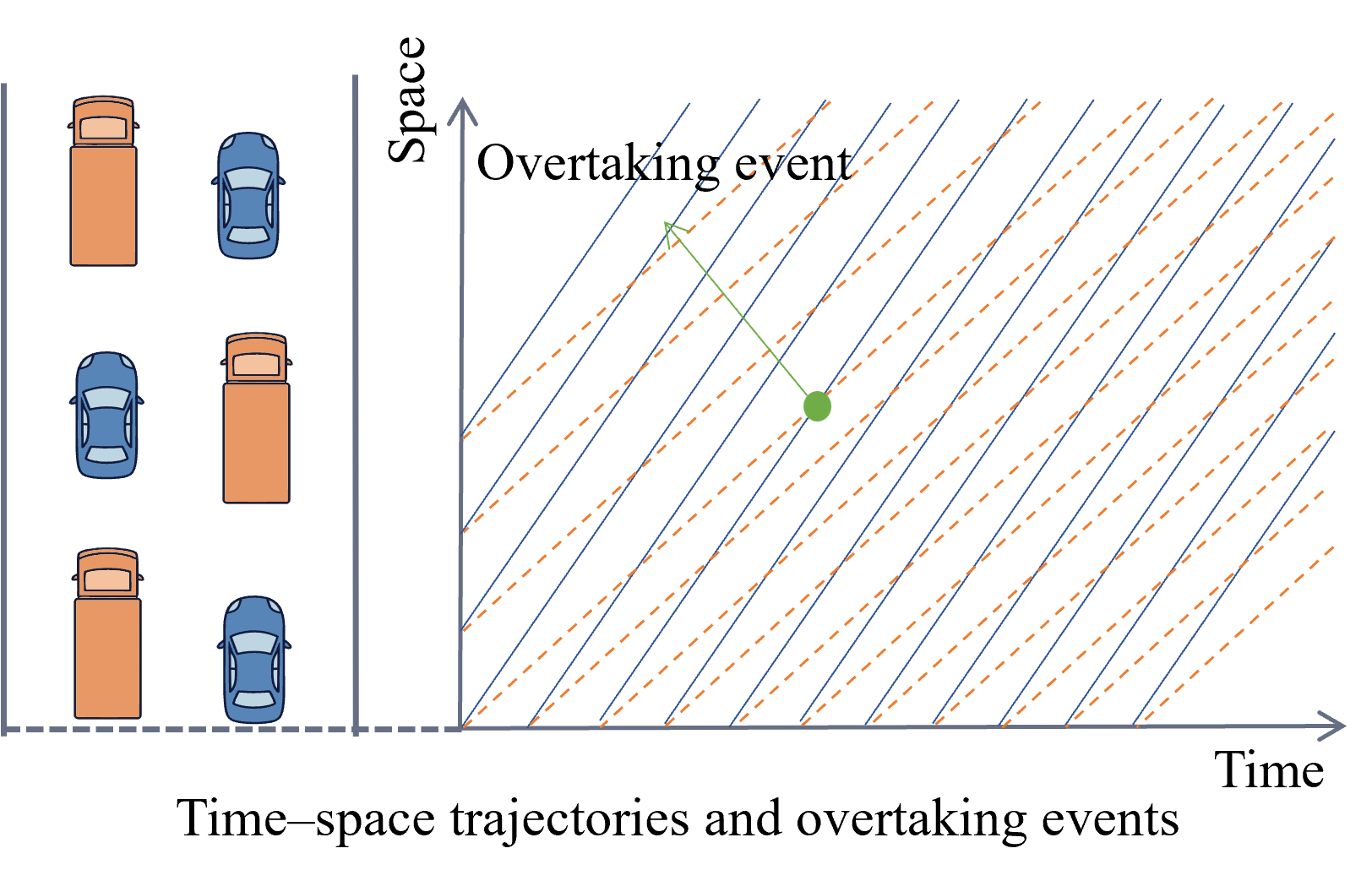}
  \caption{Microscopic interpretation of perceived framework in mixed traffic. Time--space trajectories illustrate overtaking events between vehicle classes.}
  \label{fig:microscopic_interpretation}
\end{figure}

We introduce the notion of relative passing flow to characterize microscopic overtaking activity between classes. The underlying overtaking behavior can be visualized using time--space trajectories, as illustrated in Fig.~\ref{fig:microscopic_interpretation}. Specifically, the passing flow of class-$i$ vehicles relative to class-$j$ vehicles is defined as
\begin{align}
q_{ij}^{\mathrm{passing}}
= \rho_i (u_i - u_j).
\label{eq:relative_passing_flow}
\end{align}

When $u_i > u_j$, class-$i$ vehicles travel faster than class-$j$ vehicles and therefore overtake them, yielding $q_{ij}^{\mathrm{passing}} > 0$. This definition admits a clear physical interpretation and satisfies intuitive limiting cases. For instance, if class-$j$ vehicles are stationary ($u_j = 0$), then
\begin{align}
q_{ij}^{\mathrm{passing}} = \rho_i u_i = q_i,
\end{align}
which corresponds to the total flow of class-$i$ vehicles.

Dividing \eqref{eq:relative_passing_flow} by the number of class-$i$ vehicles $n_i$, we define the relative passing rate
\begin{align}
r_{ij}^{\mathrm{pass}}
= \frac{q_{ij}^{\mathrm{passing}}}{n_i}
= \frac{1}{L}(u_i - u_j).
\end{align}
This quantity represents the average net overtaking rate of a representative class-$i$ vehicle relative to class-$j$ vehicles. In particular, $r_{ij}^{\mathrm{pass}} > 0$ indicates that, on average, each class-$i$ vehicle overtakes class-$j$ vehicles over time. This quantity corresponds to the frequency of overtaking events observed in the time--space trajectories in Fig.~\ref{fig:microscopic_interpretation}.

This normalization converts the aggregate passing flow into a per-vehicle measure, providing a direct link between macroscopic traffic variables and vehicle-level interaction behavior. In particular, a larger speed advantage $u_i - u_j$ implies a higher overtaking frequency for individual class-$i$ vehicles.

Next, we relate the relative passing rate to the proposed perceived-dimension framework. Recall that the speed of class-$i$ vehicles is determined by a nominal mapping applied to the perceived density,
\begin{align}
u_i = u_i^{\mathrm{nom}}(\rho_i^{\mathrm{per}}),
\end{align}
while the speed of class-$j$ vehicles is represented by a raw interaction function
\begin{align}
u_j = u_j^{\mathrm{raw}}(\rho_i, \rho_j).
\end{align}

Substituting these expressions into the definition of $r_{ij}^{\mathrm{pass}}$ yields
\begin{align}
r_{ij}^{\mathrm{pass}}
= \frac{1}{L}
\left[
u_i^{\mathrm{nom}}(\rho_i^{\mathrm{per}})
-
u_j^{\mathrm{raw}}(\rho_i, \rho_j)
\right].
\end{align}

Using the equivalent decomposition forms of perceived density, this expression can be written as
\begin{align}
r_{ij}^{\mathrm{pass}}
&=
\frac{1}{L}
\left[
u_i^{\mathrm{nom}}(\rho_i + \rho_{ji}^{\mathrm{fric}})
-
u_j^{\mathrm{raw}}(\rho_i, \rho_j)
\right], \\
&=
\frac{1}{L}
\left[
u_i^{\mathrm{nom}}(\rho_i + \rho_j - \rho_{ji}^{\mathrm{perm}})
-
u_j^{\mathrm{raw}}(\rho_i, \rho_j)
\right].
\end{align}

Since the nominal speed function $u_i^{\mathrm{nom}}(\cdot)$ is monotonically decreasing in density, an increase in $\rho_i^{\mathrm{per}}$ (equivalently, in $\rho_{ji}^{\mathrm{fric}}$) reduces $u_i$, whereas an increase in $\rho_{ji}^{\mathrm{perm}}$ increases $u_i$. Consequently, the relative passing rate $r_{ij}^{\mathrm{pass}}$ is decreasing in $\rho_i^{\mathrm{per}}$ and $\rho_{ji}^{\mathrm{fric}}$, and increasing in $\rho_{ji}^{\mathrm{perm}}$.

Therefore, $\rho_i^{\mathrm{per}}$, $\rho_{ji}^{\mathrm{fric}}$, and $\rho_{ji}^{\mathrm{perm}}$ admit a direct microscopic interpretation in terms of overtaking opportunities, which are visually represented by overtaking events in Fig.~\ref{fig:microscopic_interpretation}. A larger perceived density corresponds to a lower speed and hence fewer passing events; a larger friction density represents stronger obstruction from class-$j$ vehicles and thus a lower passing flow; whereas a larger permeability density indicates more available passing opportunities and therefore a higher passing flow.

This microscopic interpretation is fully consistent with the analytical relationship above. For clarity, the monotonic relationships between the relative passing rate and the three decomposition variables, together with their microscopic interpretations, are summarized in Table~\ref{tab:passing_interpretation}.

\begin{table}[t]
\centering
\caption{Monotonic relationship between relative passing rate and decomposition variables, and their microscopic interpretations.}
\label{tab:passing_interpretation}
\begin{tabular}{l c p{9.5cm}}
\toprule
Quantity &
Effect on $r_{ij}^{\mathrm{pass}}$ &
Microscopic interpretation \\
\midrule
$\rho_i^{\mathrm{per}}$
& Decreasing
& Higher perceived congestion reduces speed and passing. \\

$\rho_{ji}^{\mathrm{fric}}$
& Decreasing
& Stronger obstruction from class-$j$ traffic. \\

$\rho_{ji}^{\mathrm{perm}}$
& Increasing
& More overtaking opportunities. \\
\bottomrule
\end{tabular}
\end{table}

\section{Model Comparison}\label{sec:compare}

In this section, we apply the proposed perceived-density framework to several representative mixed traffic flow models. Each model is first mapped into the decomposition variables of perceived density, friction, and permeability, after which the resulting interaction structure is evaluated against the qualitative properties introduced in Section 3.

Because Property 1 implies Corollary 1 and Property 2 implies Corollary 2, the corresponding corollaries are not evaluated when the properties hold. When Property 1 or Property 2 is violated, we additionally examine the corresponding corollary. Property 3 and Corollary 3 are equivalent and therefore assessed only once. We also discuss the applicability of the performance indicator introduced in Section 3.4.

\subsection{Wong and Wong (2002), Jin and Zhang (2004), Ngoduy and Liu (2007), Van Lint et al. (2008)}

The one-pipe mixed traffic model represents all vehicle classes within a single aggregated traffic stream and has been widely adopted due to its simplicity and analytical tractability.
Under this paradigm, heterogeneous vehicles are assumed to fully share roadway resources at all times. In this subsection, we examine whether such a formulation can endogenously generate class-dependent perceived densities and whether it admits meaningful interpretations in terms of friction and permeability within the proposed perceived-density framework.

\paragraph{Original formulation.}
Let $i\in\{1,2\}$ denote a vehicle class and let $j\neq i$. In one-pipe models, all vehicle classes experience the same traffic state, and the speed of each class depends solely on the total density:
\begin{equation}
u_i = U_i(\rho_i + \rho_j).
\end{equation}

\paragraph{Decomposition under the proposed framework.}
Comparing the above formulation with the definition of perceived density, we obtain
\begin{equation}
\rho_i^{\mathrm{per}} = \rho_i + \rho_j,
\qquad
\rho_{ji}^{\mathrm{fric}} = \rho_j,
\qquad
\rho_{ji}^{\mathrm{perm}} = 0.
\label{eq:1pipe_decomposition}
\end{equation}

\paragraph{Property diagnosis.}
The above decomposition satisfies the monotonicity requirement of perceived density (Property~1), since $\rho_i^{\mathrm{per}}$ increases monotonically with both $\rho_i$ and $\rho_j$.

However, two fundamental limitations arise. Because both vehicle classes perceive exactly the same effective density, regardless of their physical characteristics. Consequently, the strict perception imbalance required by Property~2 and Corollary~2 cannot occur. This implies that no class-dependent perception asymmetry can be generated.

From \eqref{eq:1pipe_decomposition}, the friction conversion coefficient satisfies
$\frac{\partial \rho_{ji}^{\mathrm{fric}}}{\partial \rho_j} = 1$, which violates the boundedness requirement in Property~3. This indicates that vehicles of different classes are perceived as perfectly equivalent in terms of obstruction, with neither amplification nor dilution effects.

Taken together, these violations imply that cross-class permeability is identically zero and that perceived densities collapse to the total density. Therefore, the one-pipe model does not admit a meaningful decomposition into frictional and permeable components.

\paragraph{Implication.}
These limitations stem directly from the core assumption of the one-pipe regime, in which heterogeneous vehicle classes are forced to share a single traffic stream. Under this assumption, overtaking, creeping, and asymmetric interactions are explicitly excluded, and heterogeneity is reduced to a purely nominal distinction without behavioral or spatial consequences. As a result, the one-pipe model cannot represent a two-pipe regime with endogenous roadway resource sharing between classes, and neither the equilibrium road-space share $p_m^*$ nor the performance indicator $\rho_{\mathrm{eff}}$ can be defined.

\subsection{Daganzo (1997)}

\cite{daganzo_continuum_1997} proposes a two-regime representation for two-class traffic on facilities with special lanes, consisting of a one-pipe regime and a two-pipe regime.
This framework is among the earliest attempts to incorporate class separation into macroscopic modeling.
In this subsection, we examine whether regime switching alone can represent endogenous interactions between vehicle classes, and whether friction and permeability admit meaningful interpretations under the proposed framework.

\paragraph{Original formulation.}
In the one-pipe regime, both classes share a common traffic state,
and the class-$i$ speed depends on the total density, as in the
standard one-pipe formulation:

\begin{equation}
u_i = U_i(\rho_i+\rho_j).
\label{eq:daganzo_1pipe_original}
\end{equation}
In the two-pipe regime, the two classes are effectively separated into distinct lane groups.
Let $p_i\in(0,1]$ denote the fraction of road space allocated to class $i$, with $p_1+p_2=1$.
Then class-$i$ speed depends on its per-lane density:
\begin{equation}
u_i = U_i\!\left(\frac{\rho_i}{p_i}\right).
\label{eq:daganzo_2pipe_original}
\end{equation}

\paragraph{Decomposition under the proposed framework.}
We map \eqref{eq:daganzo_1pipe_original}--\eqref{eq:daganzo_2pipe_original} into the proposed decomposition variables $\rho_i^{\mathrm{per}}$, $\rho_{ji}^{\mathrm{fric}}$, and $\rho_{ji}^{\mathrm{perm}}$.

\smallskip
\noindent\textbf{(i) One-pipe regime.}
Comparison of \eqref{eq:daganzo_1pipe_original} with the perceived-density formulation yields
\begin{equation}
\rho_i^{\mathrm{per}}=\rho_i+\rho_j,
\qquad
\rho_{ji}^{\mathrm{fric}}=\rho_j,
\qquad
\rho_{ji}^{\mathrm{perm}}=0.
\label{eq:daganzo_1pipe_decomp}
\end{equation}

\smallskip
\noindent\textbf{(ii) Two-pipe regime.}
From \eqref{eq:daganzo_2pipe_original}, the perceived density of class $i$ is
\begin{equation}
\rho_i^{\mathrm{per}}=\frac{\rho_i}{p_i}.
\end{equation}
Using $\rho_i^{\mathrm{per}}=\rho_i+\rho_{ji}^{\mathrm{fric}}$ and $\rho_j=\rho_{ji}^{\mathrm{fric}}+\rho_{ji}^{\mathrm{perm}}$ gives
\begin{equation}
\rho_i^{\mathrm{per}}=\frac{\rho_i}{p_i},
\qquad
\rho_{ji}^{\mathrm{fric}}=\rho_i\frac{p_j}{p_i},
\qquad
\rho_{ji}^{\mathrm{perm}}=\rho_j-\rho_i\frac{p_j}{p_i}.
\label{eq:daganzo_2pipe_decomp}
\end{equation}

\paragraph{Property diagnosis.}
Because the Daganzo (1997) framework is explicitly regime-dependent, we analyze the two regimes separately.

In the two-pipe regime, the decomposition \eqref{eq:daganzo_1pipe_decomp} is identical to the generic one-pipe mapping discussed in the previous subsection.
Therefore, this regime satisfies the monotonicity requirement of perceived density (Property~1) but violates the perception-consistency and conversion-consistency requirements (Properties~2 and~3).
In particular, perceived densities collapse to the total density and cross-class permeability is identically zero.
These limitations are inherent to the one-pipe assumption and will not be repeated here.

In the two-pipe regime, vehicle classes are segregated into separate lane groups with fixed roadway shares.
Consequently, the perceived density of each class depends solely on its own density, and is independent of the density of the other class.
This directly violates the cross-class monotonicity requirement in Property~1.

Under the decomposition \eqref{eq:daganzo_2pipe_decomp}, the friction term does not arise from cross-class interaction.
Instead, it is entirely induced by the static lane-allocation ratio $p_j/p_i$ and scales with the own-class density rather than the impeding-class density.
Therefore, Corollary~1 is violated and the corresponding conversion coefficient is identically zero, which also violates the boundedness and directional-consistency requirement in Property~3.

Despite these limitations, the two-pipe regime generally yields nonzero permeability density in \eqref{eq:daganzo_2pipe_decomp}.
Moreover, the permeability-balance condition in Property~2 holds generically, since
\begin{equation}
\rho_{ij}^{\mathrm{perm}}\,\rho_{ji}^{\mathrm{perm}}
=
-\frac{(\rho_i p_j-\rho_j p_i)^2}{p_i p_j}< 0,
\end{equation}
with strict inequality away from the boundary $\rho_i p_j=\rho_j p_i$.

\paragraph{Implication.}
Although Daganzo (1997) introduces a two-pipe regime, the class-specific roadway allocation is fixed exogenously and does not arise from state-dependent roadway resource competition.
Regime switching therefore changes the functional form of interaction but does not endogenously generate permeability or friction.
As a result, the minimum required share $p_m^*$ and the effective density ratio $\rho_{\mathrm{eff}}$ cannot be constructed in a meaningful way.

\subsection{Fan and Work (2015)}

\cite{fan_heterogeneous_2015} propose a two-class heterogeneous traffic model with a phase transition between a noncreeping regime and a creeping regime.
Class~1 represents smaller and more agile vehicles, while class~2 represents larger vehicles.
The model aims to capture the macroscopic effect of creeping by allowing class~1 vehicles to continue moving when class~2 vehicles become fully stopped.
In this subsection, we examine whether regime switching in this model can generate perceived density through cross-class interactions, and whether the creeping behavior can be interpreted in terms of friction and permeability under the proposed framework.

\paragraph{Original formulation.}
In the noncreeping regime, the model follows the standard one-pipe assumption:
\begin{equation}
u_i = U_i(\rho_i+\rho_j).
\label{eq:fan_noncreeping_original}
\end{equation}

In the creeping regime, class~2 vehicles are fully stopped, while class~1 vehicles continue to advance:
\begin{equation}
u_1 = U_1(\rho_1+\rho_2),
\qquad
u_2 = 0 .
\label{eq:fan_creeping_original}
\end{equation}

\paragraph{Decomposition under the proposed framework.}

In the noncreeping regime, the formulation \eqref{eq:fan_noncreeping_original} coincides with a one-pipe structure.
Mapping it into the proposed decomposition yields
\begin{equation}
\rho_i^{\mathrm{per}}=\rho_i+\rho_j,
\qquad
\rho_{ji}^{\mathrm{fric}}=\rho_j,
\qquad
\rho_{ji}^{\mathrm{perm}}=0.
\label{eq:fan_noncreeping_decomp}
\end{equation}

In the creeping regime, class~2 vehicles are fully immobilized.
For the moving class~1, the speed still depends on the total density, implying
\begin{equation}
\rho_1^{\mathrm{per}}=\rho_1+\rho_2,
\qquad
\rho_{21}^{\mathrm{fric}}=\rho_2,
\qquad
\rho_{21}^{\mathrm{perm}}=0 .
\end{equation}
For class 2, $u_2 = 0$ corresponds to operation at the jam density,
implying a saturated perceived density. Using
$\rho_2^{\mathrm{per}} = \rho_2 + \rho_{12}^{\mathrm{fric}}$, we obtain
\begin{equation}
\rho_2^{\mathrm{per}} = \rho_1 + \rho_2 \ge \rho_2^{*}, 
\qquad
\rho_{12}^{\mathrm{fric}} = \rho_1,
\qquad
\rho_{12}^{\mathrm{perm}} = 0 .
\end{equation}

\paragraph{Property diagnosis.}
Because the Fan--Work model is explicitly regime-dependent, we analyze the two regimes separately.

\smallskip
\noindent\textbf{(i) Noncreeping regime.}
The decomposition \eqref{eq:fan_noncreeping_decomp} is identical to that of generic one-pipe models.
Therefore, this regime satisfies the monotonicity requirement of perceived density (Property~1) but violates the perception-consistency and conversion-consistency requirements (Properties~2 and~3).
In particular, perceived densities collapse to the total density and cross-class permeability is identically zero.

\smallskip
\noindent\textbf{(ii) Creeping regime.}
Although class~2 vehicles are fully immobilized, the perceived density of the moving class~1 still follows the same one-pipe perception structure as in the noncreeping regime.
Consequently, creeping is not represented through interaction-induced permeability.

Under this mapping, the creeping regime inherits the limitations of one-pipe models.
Perceived density depends only on the total density and therefore fails to reflect asymmetric interaction mechanisms, violating perception consistency (Property~2).
Moreover, the cross-class friction terms $\rho_{21}^{\mathrm{fric}}=\rho_2^J$ and $\rho_{12}^{\mathrm{fric}}=\rho_1$ are fixed and do not respond to marginal changes in the impeding class, so the boundedness and directional-consistency requirement in Property~3 is violated.
As a result, permeability remains identically zero ($\rho_{21}^{\mathrm{perm}}=\rho_{12}^{\mathrm{perm}}=0$), and Corollary~2 is also violated.

\paragraph{Implication.}
The Fan--Work model captures the macroscopic outcome of creeping by imposing a unilateral speed constraint on class~2 vehicles, while preserving a one-pipe perception structure for the moving traffic.
Thus, creeping is encoded as a regime-specific rule rather than an natural consequence of heterogeneous interactions.
Neither regime admits a two-pipe configuration with endogenous roadway resource sharing between classes.
Therefore, the minimum required share $p_m^*$ and the effective density ratio $\rho_{\mathrm{eff}}$ cannot be constructed.

\subsection{Qian et al. (2017), Logghe and Immers (2008)}

\cite{sean_qian_modeling_2017} and \cite{logghe_multi-class_2008} propose closely related two-class macroscopic models built on the concept of perceived equivalent density.
Unlike one-pipe models, heterogeneous interactions are represented through class-specific perceived densities, and the interaction structure is explicitly regime-dependent.
In this subsection, we examine (i) whether the resulting perceived-density mappings satisfy the proposed qualitative properties across regimes, and (ii) whether a two-pipe interpretation with meaningful $p_m^*$ and $\rho_{\mathrm{eff}}$ can be consistently constructed.

\paragraph{Original formulation.}
Three regimes are distinguished: a free-flow regime, a semi-congested regime in which one class is constrained to remain in free flow, and a fully congested regime in which both classes share a common speed.
The perceived densities in these regimes are given by \eqref{eq:qian_free_original}--\eqref{eq:qian_full_original}.

In the free-flow regime,
\begin{equation}
\rho_i^{\mathrm{per}}
= \rho_i + \frac{\rho_i^c}{\rho_j^c}\rho_j,
\qquad
\rho_i^{\mathrm{per}} \le \rho_i^c ,
\label{eq:qian_free_original}
\end{equation}
where $\rho_i^c$ denotes the critical density of class~$i$.

In the semi-congested regime, class~$i$ is affected by class~$j$ while class~$j$ is constrained to remain in free flow:
\begin{equation}
\rho_i^{\mathrm{per}}
= \rho_i + \frac{\rho_i}{\rho_j^c-\rho_j}\rho_j,
\qquad
\rho_j^{\mathrm{per}} = \rho_j^c ,
\qquad
\rho_i^{\mathrm{per}} \le \rho_i^N .
\label{eq:qian_semi_original}
\end{equation}

In the fully congested regime, both classes share a common speed and the perceived density is implicitly defined via a space-split parameter $\alpha_i$:
\begin{equation}
\rho_i^{\mathrm{per}} = \frac{\rho_i}{\alpha_i},
\qquad
\alpha_i
= \frac{w_i-w_j+\rho_j^J w_j/\rho_j}
{\rho_j^J w_j/\rho_j + \rho_i^J w_i/\rho_i},
\label{eq:qian_full_original}
\end{equation}
where $w_i$ and $\rho_i^J$ denote the backward wave speed and jam density of class~$i$, respectively.

\paragraph{Decomposition under the proposed framework.}
We map each regime into the proposed decomposition variables $\rho_{ji}^{\mathrm{fric}}$ and $\rho_{ji}^{\mathrm{perm}}$.

In the Free-flow regime, from \eqref{eq:qian_free_original},
\begin{equation}
\rho_{ji}^{\mathrm{fric}}
= \frac{\rho_i^c}{\rho_j^c}\rho_j,
\qquad
\rho_{ji}^{\mathrm{perm}}
= \left(1-\frac{\rho_i^c}{\rho_j^c}\right)\rho_j.
\label{eq:qian_free_decomp}
\end{equation}

In the semi-congested regime, for the congested class~$i$,
\begin{equation}
\rho_{ji}^{\mathrm{fric}}
= \frac{\rho_i}{\rho_j^c-\rho_j}\rho_j,
\qquad
\rho_{ji}^{\mathrm{perm}}
= \left(1-\frac{\rho_i}{\rho_j^c-\rho_j}\right)\rho_j.
\label{eq:qian_semi_decomp_1}
\end{equation}
For the free-flow-constrained class~$j$,
\begin{equation}
\rho_{ij}^{\mathrm{fric}} = \rho_j^c-\rho_j,
\qquad
\rho_{ij}^{\mathrm{perm}} = \rho_i+\rho_j-\rho_j^c .
\label{eq:qian_semi_decomp_2}
\end{equation}

In the fully congested regime, using \eqref{eq:qian_full_original}, the friction and permeability can be written as
\begin{equation}
\rho_{ji}^{\mathrm{fric}} =\left(\frac{1}{\alpha_i}-1\right)\rho_i,
\qquad
\rho_{ji}^{\mathrm{perm}} = \rho_j+ \left(1-\frac{1}{\alpha_i}\right)\rho_i.
\label{eq:qian_con_decomp}
\end{equation}

\paragraph{Propert diagnosis.}
Because the interaction structure is regime-dependent, we evaluate the proposed properties regime by regime.
Across all regimes, the central question is whether friction conversion admits a consistent interpretation and whether permeability captures interaction-induced asymmetry rather than regime artifacts.

\smallskip
\noindent\textbf{(i) Free-flow regime.}
The decomposition \eqref{eq:qian_free_decomp} is linear.
Hence $\rho_i^{\mathrm{per}}$ is strictly increasing in both $\rho_i$ and $\rho_j$, and Property~1 holds.
Moreover, when $\rho_i^c\neq\rho_j^c$, the permeability terms
\[
\rho_{ji}^{\mathrm{perm}}=\left(1-\frac{\rho_i^c}{\rho_j^c}\right)\rho_j,
\qquad
\rho_{ij}^{\mathrm{perm}}=\left(1-\frac{\rho_j^c}{\rho_i^c}\right)\rho_i
\]
have opposite signs, implying $\rho_{ij}^{\mathrm{perm}}\rho_{ji}^{\mathrm{perm}}<0$ and thus satisfying the perception-consistency condition in Property~2. Finally, the friction conversion coefficient is constant,
\[
\frac{\partial \rho_{ji}^{\mathrm{fric}}}{\partial \rho_j}=\frac{\rho_i^c}{\rho_j^c},
\]
and satisfies the boundedness requirement in Property~3 provided the parameter ordering is fixed.

\smallskip
\noindent\textbf{(ii) Semi-congested regime.}
In this regime, the perception structure becomes asymmetric.
The congested class~$i$ has $\rho_i^{\mathrm{per}}$ increasing in both $\rho_i$ and $\rho_j$,
while the other class~$j$ has a saturated perceived density
$\rho_j^{\mathrm{per}}=\rho_j^c$.
Therefore, cross-class monotonicity in Property~1 is violated.
Nevertheless, Property~2 remains satisfied because the deviations
$\rho_i^{\mathrm{per}}-\rho_{\mathrm{total}}$ and
$\rho_j^{\mathrm{per}}-\rho_{\mathrm{total}}$
always have opposite signs throughout the admissible domain:
\begin{equation}
\left(\rho_i^{\mathrm{per}}-\rho_{\mathrm{total}}\right)\left(\rho_j^{\mathrm{per}}-\rho_{\mathrm{total}}\right)=-\frac{\left(\rho_i+\rho_j-\rho_j^c\right)^2}{\rho_j^c-\rho_j}\rho_j<0
\end{equation}

The main limitation of this regime is the conversion mechanism.
From \eqref{eq:qian_semi_decomp_1}, the friction conversion coefficient for the congested class is
\[
\frac{\partial \rho_{ji}^{\mathrm{fric}}}{\partial \rho_j}
=\frac{\rho_i\rho_j^c}{(\rho_j^c-\rho_j)^2},
\]
which varies with the state and can cross unity as $\rho_j$ changes.
Equivalently, sustaining free flow for class~$j$ implicitly requires increasingly aggressive (and state-dependent) reallocation of road space, so the same impeding class may be mapped to "less than one" or "more than one" equivalent unit depending on the operating state.
This violates the boundedness and consistency requirement in Property~3 and propagates directly to the permeability term via $\rho_{ji}^{\mathrm{perm}}=\rho_j-\rho_{ji}^{\mathrm{fric}}$, which becomes non-monotone in $\rho_j$.

\smallskip
\noindent\textbf{(iii) Fully congested regime.}

In the fully congested regime, the perceived density of class $i$ is given by
\begin{align}
\rho_i^{\mathrm{per}}
&= \frac{\rho_j^J w_j/\rho_j + \rho_i^J w_i/\rho_i}
{w_i - w_j + \rho_j^J w_j/\rho_j}\,\rho_i ,
\\
\frac{\partial \rho_i^{\mathrm{per}}}{\partial \rho_i}
&= \frac{\rho_j^J w_j/\rho_j}
{w_i - w_j + \rho_j^J w_j/\rho_j},
\\
\frac{\partial \rho_i^{\mathrm{per}}}{\partial \rho_j}
&= 
\frac{\rho_i^J \rho_j^J w_i w_j
- (w_i - w_j)\rho_i \rho_j^J w_j}
{\left[(w_i - w_j)\rho_j + \rho_j^J w_j\right]^2}.
\end{align}

For densities in the admissible range $0 < \rho_i < \rho_i^J$, both partial derivatives satisfy
$\frac{\partial \rho_i^{\mathrm{per}}}{\partial \rho_i} > 0,
\frac{\partial \rho_i^{\mathrm{per}}}{\partial \rho_j} > 0 .$
Hence, Property~1 holds in the fully congested regime.

Moreover, using $\alpha_i+\alpha_j=1$ gives
\begin{align}
(\rho_i^{\mathrm{per}}-\rho_{\mathrm{total}})(\rho_j^{\mathrm{per}}-\rho_{\mathrm{total}})
=
-\frac{(\rho_i\alpha_j-\rho_j\alpha_i)^2}{\alpha_i\alpha_j}
<0,
\end{align}
except on the boundary $\rho_i\alpha_j=\rho_j\alpha_i$. 
Therefore, Property~2 holds generically.

In the fully congested regime, the friction from class $j$ to class $i$ is
\begin{align}
\rho_{ji}^{\mathrm{fric}}
&= \frac{\rho_i^J w_i/\rho_i - w_i + w_j}
{w_i-w_j+\rho_j^J w_j/\rho_j}\rho_i .
\end{align}

Differentiating with respect to $\rho_j$ gives
\begin{align}
\frac{\partial \rho_{ji}^{\mathrm{fric}}}{\partial \rho_j}
=
\frac{\bigl(\rho_i^J w_i-(w_i-w_j)\rho_i\bigr)\rho_j^J w_j}
{\bigl((w_i-w_j)\rho_j+\rho_j^J w_j\bigr)^2}.
\end{align}

Under the model assumption $w_i>w_j$, the above derivative decreases monotonically with $\rho_j$. 
For a nonempty parameter range it exceeds unity at small $\rho_j$ but falls below unity as $\rho_j$ increases (see Appendix~\ref{app:qian_fully}). 
Hence the implied conversion coefficient may be larger than one in some traffic states but smaller than one in others. This state dependence violates the boundedness and directional consistency required by Property~3.

\paragraph{Performance indicator.}

In this framework, the effective-density ratio $\rho_{\mathrm{eff}}$ is meaningful only when the model admits a two-pipe interpretation
with an explicit minimum required road share $p_m^*$. This occurs only in regimes where one class is constrained to remain in free flow, which allows $p_m^*$ to be defined as the minimum roadway share needed to sustain that constraint.

In the free-flow regime, the perceived-density mapping \eqref{eq:qian_free_original}--\eqref{eq:qian_free_decomp} does not introduce an explicit space-split variable. Nevertheless, one can embed the regime into the performance indicator construction by interpreting the free-flow feasibility condition as a capacity-share constraint. In particular, the minimum share required for class~$j$ to remain uncongested is
\begin{equation}
p_j^*=\frac{\rho_j}{\rho_j^c},
\qquad
\text{with feasibility }
\frac{\rho_i}{\rho_i^c}+\frac{\rho_j}{\rho_j^c}\le1 .
\end{equation}
Using $\rho_i^{\mathrm{per}}=\rho_i+\frac{\rho_i^c}{\rho_j^c}\rho_j$, we obtain
\begin{equation}
\rho_{\mathrm{eff}}
=
\frac{\displaystyle \frac{\rho_i}{1-p_j^*}}{\rho_i^{\mathrm{per}}}
=
\frac{\displaystyle \frac{\rho_i}{1-\rho_j/\rho_j^c}}
{\rho_i+\frac{\rho_i^c}{\rho_j^c}\rho_j}
\le 1,
\end{equation}
where the inequality follows directly from the feasibility condition. Therefore, performance indicator is satisfied whenever the free-flow regime is feasible.
Importantly, in this regime $\rho_{\mathrm{eff}}$ does not provide additional discriminative power beyond the feasibility constraint itself: the construction reduces to a restatement of the free-flow admissible set.

In the semi-congested regime, class~$j$ is constrained to remain in free flow with $\rho_j^{\mathrm{per}}=\rho_j^c$, which again implies
\begin{equation}
p_j^*=\frac{\rho_j}{\rho_j^c}.
\end{equation}
Using $\rho_i^{\mathrm{per}}=\rho_i+\frac{\rho_i}{\rho_j^c-\rho_j}\rho_j$, we obtain
\begin{equation}
\rho_{\mathrm{eff}}
=
\frac{\displaystyle \frac{\rho_i}{1-p_j^*}}{\rho_i^{\mathrm{per}}}
=1 .
\end{equation}
Hence, performance indicator holds in a degenerate sense in the semi-congested regime.

\paragraph{Implication.}
Compared with one-pipe models, the Qian/Logghe--Immers framework introduces genuine class-specific perceived densities and achieves perception consistency (Property~2) in most regimes.
However, regime-dependent constraints (free-flow enforcement and common-speed coupling) induce state-dependent friction conversion that can switch from “dilution” to “amplification” across the admissible domain, violating the conversion-consistency requirement (Property~3).
Therefore, while the framework captures heterogeneous outcomes through regime switching, it does not provide a globally consistent friction--permeability interpretation across regimes.

\subsection{Li et al. (2022)}

\cite{li_equilibrium_2022} propose a new game theoretic approach to model mixed autonomy traffic flow. A defining feature of this approach is the introduction of endogenous road-space shares, which allows the traffic system to settle into two qualitatively distinct equilibria: a spatially separated (2-pipe) equilibrium when the total claimed road space is within capacity limits, and a fully mixed (1-pipe) equilibrium characterized by a common speed when demand exceeds capacity. In this subsection, we examine how each equilibrium maps into the proposed perceived density decomposition and whether the induced friction and permeability  satisfy Properties~1--3. We also discuss when the performance indicator $(p_m^*,\rho_{\mathrm{eff}})$ is meaningful.

\paragraph{Original formulation.}

Li et al.~(2022) propose a mixed-traffic equilibrium model in which each vehicle class selects a desired road-space share $p_i\in(0,1]$. 
The resulting equilibrium speed depends on whether the total claimed road space exceeds the available capacity. 
Specifically, the equilibrium speed of class~$i$ is given by
\begin{equation}
U_i(\rho_1,\rho_2,p_1,p_2)=
\begin{cases}
u_i(\rho_i/p_i), & p_1+p_2\le1,\\[6pt]
u_{\mathrm{1\text{-}pipe}}(\rho_1,\rho_2), & p_1+p_2>1.
\end{cases}
\label{eq:li2022_original}
\end{equation}
The first case corresponds to a spatially separated (2-pipe) equilibrium, whereas the second case represents a fully mixed (1-pipe) equilibrium with a common speed.

\paragraph{Decomposition under the proposed framework.}

\noindent\textbf{(i) 2-pipe equilibrium ($p_1+p_2\le1$).}
In this regime, \eqref{eq:li2022_original} implies that the observed speed of class~$i$ follows the nominal relation evaluated at an effective density $\rho_i/p_i$. 
Accordingly, the perceived density under our framework is
\begin{equation}
\rho_i^{\mathrm{per}}=\frac{\rho_i}{p_i}.
\end{equation}

Using the decomposition identities
$\rho_i^{\mathrm{per}}=\rho_i+\rho_{ji}^{\mathrm{fric}}$
and
$\rho_i^{\mathrm{per}}=\rho_i+\rho_j-\rho_{ji}^{\mathrm{perm}}$,
we obtain
\begin{equation}
\rho_i^{\mathrm{per}}=\frac{\rho_i}{p_i},
\qquad
\rho_{ji}^{\mathrm{fric}}=\left(\frac{1}{p_i}-1\right)\rho_i,
\qquad
\rho_{ji}^{\mathrm{perm}}=\rho_j+\left(1-\frac{1}{p_i}\right)\rho_i.
\label{eq:li2022_2pipe_decomp}
\end{equation}

\noindent\textbf{(ii) 1-pipe equilibrium ($p_1+p_2>1$).}

In this regime, both classes travel at a common equilibrium speed $u^*=u_{\mathrm{1\text{-}pipe}}(\rho_1,\rho_2)$. Assuming class-specific fundamental diagrams of the form $u_i(\rho)=u(\rho/a_{ii})$, the equilibrium condition implies
\begin{equation}
\frac{1}{u^{-1}(u^*)}\,\frac{1}{\rho_{\mathrm{tot}}}
\sum_{i=1}^{2}\sum_{j=1}^{2}\frac{\rho_i\rho_j}{a_{ij}}
=1,
\end{equation}
which leads to
\begin{equation}
u^{-1}(u^*)=\frac{1}{\rho_{\mathrm{tot}}}
\sum_{i=1}^{2}\sum_{j=1}^{2}\frac{\rho_i\rho_j}{a_{ij}}.
\end{equation}
Consequently, the perceived density of class~$i$ can be written as
\begin{equation}
\rho_i^{\mathrm{per}}
=\frac{a_{ii}}{\rho_{\mathrm{tot}}}
\sum_{i=1}^{2}\sum_{j=1}^{2}\frac{\rho_i\rho_j}{a_{ij}}.
\end{equation}
Applying the decomposition framework gives
\begin{equation}
\rho_{ji}^{\mathrm{fric}}=\frac{a_{ii}}{\rho_{\mathrm{tot}}}
\sum_{i=1}^{2}\sum_{j=1}^{2}\frac{\rho_i\rho_j}{a_{ij}}-\rho_i,
\qquad
\rho_{ji}^{\mathrm{perm}}=\rho_i+\rho_j-\frac{a_{ii}}{\rho_{\mathrm{tot}}}
\sum_{i=1}^{2}\sum_{j=1}^{2}\frac{\rho_i\rho_j}{a_{ij}}.
\label{eq:li2022_1pipe_decomp}
\end{equation}

\paragraph{Property diagnosis.}
We now examine whether the perceived-density formulation of
Li et al.~(2022) satisfies the three diagnostic properties
introduced in this study.
Before analyzing these properties, we first identify which
equilibrium regimes are admissible under the adopted specification.

In Li et al.~(2022), the equilibrium structure depends on whether the
minimum road shares required by the two classes satisfy
\begin{equation}
p_1^*(\rho_1,\rho_2)+p_2^*(\rho_1,\rho_2)< 1.
\label{eq:2pipe_feasible}
\end{equation}
If condition \eqref{eq:2pipe_feasible} holds, the two classes can occupy
separate road shares, so a 2-pipe equilibrium is feasible.
Otherwise, the available road space is insufficient to support such
separation, and the system admits only the 1-pipe equilibrium.

The minimum road share of class $i$ is defined as
\begin{equation}
p_i^*(\rho_1,\rho_2)
=
\inf\Bigl\{\,p\in(0,1]:\ u_i(\rho_i/p)\ge
u_{\mathrm{1\text{-}pipe}}(\rho_1,\rho_2)\Bigr\}.
\label{eq:li_mini_road_share}
\end{equation}

Under the equilibrium condition and the class-specific fundamental diagrams
$u_i(\rho)=u(\rho/a_{ii})$, this quantity can be written in closed form as
\begin{equation}
p_i^*
=
\frac{\rho_i\rho_{\mathrm{tot}}}
{a_{ii}\displaystyle\sum_{k=1}^{2}\sum_{\ell=1}^{2}
\frac{\rho_k\rho_\ell}{a_{k\ell}}}.
\label{eq:li_mini_road_share2}
\end{equation}

Substituting \eqref{eq:li_mini_road_share2} into
\eqref{eq:2pipe_feasible} and simplifying yields
\begin{equation}
\frac{1}{a_{11}}+\frac{1}{a_{22}}
<
\frac{1}{a_{12}}+\frac{1}{a_{21}}.
\label{eq:li_condition}
\end{equation}

Equation~\eqref{eq:li_condition} shows that, under the adopted
specification, the feasibility of the 2-pipe equilibrium depends
entirely on the scaling parameters $a_{ij}$ and is
independent of the density levels $(\rho_1,\rho_2)$.
Specifically, when \eqref{eq:li_condition} holds, a 2-pipe equilibrium
is feasible; otherwise, the system admits only the 1-pipe equilibrium.

Since the equilibrium regime is fully determined by the interaction
parameters, the property diagnosis can be conducted by examining
representative parameter configurations of $a_{ij}$.
In what follows, we consider several typical cases that correspond
to distinct interaction patterns in heterogeneous traffic.
These cases cover common and behaviorally meaningful regimes and
allow us to systematically evaluate whether the proposed properties
are satisfied.

\noindent\textbf{Case 1: $a_{11}>a_{12}>a_{21}=a_{22}=1$.}

This case represents an asymmetric interaction structure between the two vehicle classes. Class~1 vehicles can maintain smaller headways when following vehicles of the same class than when following class~2 vehicles ($a_{11}>a_{12}$), indicating more efficient within-class interactions. In contrast, class~2 vehicles exhibit no preference with respect to the
type of leading vehicles ($a_{21}=a_{22}=1$). Such a configuration is consistent with a mixed traffic scenario in which one class possesses enhanced coordination capabilities (e.g., automated vehicles), while the other class behaves in a more neutral manner (e.g., human-driven vehicles).

Under this parameter regime, condition~\eqref{eq:li_condition} is satisfied, and hence a 2-pipe equilibrium is feasible. This reflects a segregation-favoring interaction pattern, in which separating the two classes leads to improved traffic efficiency. We next examine whether the perceived-density formulation under this regime satisfies Properties~1--3.

Because 2-pipe equilibria are not unique, we adopt the surplus-splitting policy used in Li et al.~(2022) to parameterize the continuum of feasible 2-pipe equilibria:
\begin{align}
p_1 &= p_1^*+\lambda s, &
p_2 &= p_2^*+(1-\lambda)s, &
\lambda&\in(0,1), &
s &= 1-p_1^*-p_2^* .
\label{eq:li_surplus_policy}
\end{align}

Substituting \eqref{eq:li_mini_road_share2} and
\eqref{eq:li_surplus_policy} into
$\rho_i^{\mathrm{per}}=\rho_i/p_i$, and applying the parameter setting
$a_{21}=a_{22}=1$, we obtain the following expressions:
\begin{align}
\rho_1^{\mathrm{per}}
&=
\frac{
a_{12}\rho_1^2+a_{11}(a_{12}+1)\rho_1\rho_2+a_{11}a_{12}\rho_2^2
}{
a_{12}\rho_1+\bigl[a_{12}+\lambda(a_{11}-a_{12})\bigr]\rho_2
},\\
\rho_2^{\mathrm{per}}
&=
\frac{
a_{12}\rho_1^2+a_{11}(a_{12}+1)\rho_1\rho_2+a_{11}a_{12}\rho_2^2
}{
\bigl[a_{11}a_{12}+(1-\lambda)(a_{11}-a_{12})\bigr]\rho_1+a_{11}a_{12}\rho_2
}.
\end{align}

Taking partial derivatives of $\rho_1^{\mathrm{per}}$ and $\rho_2^{\mathrm{per}}$
with respect to $\rho_1$ and $\rho_2$, respectively, it can be verified that
\[
\frac{\partial \rho_i^{\mathrm{per}}}{\partial \rho_j} > 0,
\quad \forall\, i,j \in \{1,2\},
\]
for $\rho_1,\rho_2>0$, $a_{11}>a_{12}>1$, and $0<\lambda<1$.
Therefore, both perceived densities are strictly increasing in each density variable, and Property~1 is satisfied under this parameter regime. The detailed derivations are provided in Appendix~\ref{app:Li_case1_P1}.

We examine the deviation of perceived densities from the total density
$\rho_{\mathrm{tot}}=\rho_1+\rho_2$.
Under the 2-pipe equilibrium, $\rho_i^{\mathrm{per}}=\rho_i/p_i$ with
$p_1+p_2=1$, which implies
\[
\left(\rho_1^{\mathrm{per}}-\rho_{\mathrm{tot}}\right)
\left(\rho_2^{\mathrm{per}}-\rho_{\mathrm{tot}}\right)
=
-\frac{(p_2\rho_1 - p_1\rho_2)^2}{p_1 p_2} < 0.
\]
Therefore, the deviations $\rho_1^{\mathrm{per}}-\rho_{\mathrm{tot}}$
and $\rho_2^{\mathrm{per}}-\rho_{\mathrm{tot}}$ always have opposite signs,
and Property~2 is satisfied.

We next examine the sensitivity of the friction terms with respect to their own densities. Specifically, we consider
$\partial \rho_{12}^{\mathrm{fric}}/\partial \rho_1$ and $\partial \rho_{21}^{\mathrm{fric}}/\partial \rho_2$.

Under the considered parameter regime, these sensitivities deviate from unity in opposite directions. In particular, we have
\[
\frac{\partial \rho_{12}^{\mathrm{fric}}}{\partial \rho_1} < 1,
\qquad
\frac{\partial \rho_{21}^{\mathrm{fric}}}{\partial \rho_2} > 1,
\]
for all admissible $(\rho_1,\rho_2)$.

This asymmetric deviation reflects the unequal interaction structure between the two classes: the class with stronger within-class efficiency ($a_{11}>a_{12}$) exhibits a dampened self-sensitivity, while the other class exhibits an amplified response.

Therefore, the two sensitivities cannot simultaneously exceed or fall below unity, and Property~3 is satisfied. The detailed derivation is provided in Appendix~\ref{app:Li_case1_P1}.

\noindent\textbf{Case 2: $a_{11}=a_{12}>a_{21}=a_{22}$.}

This case represents a heterogeneous traffic system in which both vehicle classes are indifferent to the type of leading vehicles, i.e., their interaction behavior does not depend on whether they follow vehicles of the same class or of the other class. However, the two classes differ in their intrinsic car-following characteristics. In particular, class~1 vehicles admit systematically smaller headways than class~2 vehicles, as reflected by the larger scaling parameters ($a_{11}=a_{12}>a_{21}=a_{22}$). This configuration can be interpreted as a scenario where class~1 exhibits more efficient spacing behavior (e.g., due to advanced driving assistance or automation), while class~2 maintains more conservative spacing regardless of the surrounding traffic composition.

Under this parameter configuration, the equilibrium condition in \eqref{eq:li_condition} holds with equality, i.e.,
\[
\frac{1}{a_{11}}+\frac{1}{a_{22}}
=
\frac{1}{a_{12}}+\frac{1}{a_{21}},
\]
which corresponds to the boundary between the 2-pipe and 1-pipe regimes. In this degenerate case, the system lies at the threshold of spatial separation, and the 2-pipe equilibrium ceases to provide a strict advantage over the fully mixed state. Since the 2-pipe regime has already been analyzed in Case~1, we focus here on the 1-pipe equilibrium to examine the induced perceived-density structure at the transition boundary. This allows us to assess whether the proposed properties remain valid when the system operates under a common-speed regime. This boundary analysis provides insight into the robustness of the proposed properties when the equilibrium structure transitions from segregation to full mixing.

Under the 1-pipe equilibrium, the perceived densities admit the linear representation
\begin{align}
\rho_{1}^{\mathrm{per}}=\rho_1+a_{11}\rho_2,\quad
\rho_{2}^{\mathrm{per}}=\rho_2+\frac{1}{a_{11}}\rho_1.
\end{align}
This immediately implies that both perceived densities are strictly increasing in each density variable, and thus Property~1 is satisfied.

To examine Property~2, we consider the deviations from the total density $\rho_{\mathrm{tot}}=\rho_1+\rho_2$:
\begin{align}
\left(\rho_{1}^{\mathrm{per}}-\rho_{\mathrm{tot}}\right)\left(\rho_{2}^{\mathrm{per}}-\rho_{\mathrm{tot}}\right)
=\rho_1\rho_2\left(a_{11}-1\right)\left(\frac{1}{a_{11}}-1\right).
\end{align}
Since $a_{11}>1$, the two factors $(a_{11}-1)$ and $\left(\frac{1}{a_{11}}-1\right)$ have opposite signs, implying that the product is strictly negative for $\rho_1,\rho_2>0$. Therefore, the deviations always have opposite signs, and Property~2 is satisfied.

Finally, the friction terms are given by
\begin{align}
\rho_{21}^{\mathrm{fric}}=a_{11}\rho_2,\quad \rho_{12}^{\mathrm{fric}}=\frac{1}{a_{11}}\rho_1.
\end{align}
These expressions show that the sensitivities with respect to own densities deviate from unity in opposite directions, indicating an asymmetric conversion structure. Hence, Property~3 is satisfied.

\paragraph{Performance indicator.}

This model explicitly introduce endogenous road-space shares $p_i$. Therefore, a two-pipe interpretation with a minimum required share $p_j^*$ is available only in the 2-pipe equilibrium ($p_1+p_2\le1$).

In this regime, feasibility implies $p_j^*\le p_j$, and using $\rho_i^{\mathrm{per}}=\rho_i/p_i$,
\begin{equation}
\rho_{\mathrm{eff}}
=
\frac{\displaystyle \frac{\rho_i}{1-p_j^*}}{\rho_i^{\mathrm{per}}}
=
\frac{\displaystyle \frac{\rho_i}{1-p_j^*}}{\rho_i/p_i}
\le 1 .
\end{equation}

Hence, performance indicator is satisfied in the 2-pipe equilibrium, and the effective-density ratio quantifies how efficiently the endogenous allocation $(p_1,p_2)$ approaches the best-case lower bound implied by allocating only the minimum required share to the other class.

\paragraph{Implication.}

The above analysis shows that the Li et al. (2022) model admits a clear interpretation under the proposed perceived density framework. 
In the 2-pipe equilibrium, the endogenous road space shares generate cross-class interactions through the equilibrium allocation of roadway resources, which naturally produces both friction and permeability effects. 
In contrast, in the 1-pipe equilibrium, all vehicles share a common speed and the interaction structure becomes fixed, leading to constant conversion coefficients that do not vary with the traffic state. 
Therefore, the variation in perceived density mainly arises from the endogenous allocation of road space between vehicle classes, rather than from the regime-switching structure itself.

\subsection{Levin and Boyles (2016), Shi and Li (2021)}

\cite{levin_multiclass_2016} and \cite{shi_constructing_2021} propose a multi-class macroscopic model in which heterogeneity enters through class-dependent reaction times. In this subsection, we examine how this formulation can be embedded into the proposed perceived density decomposition and diagnose whether its induced interaction structure satisfies the basic properties introduced in Section~3.

\paragraph{Original formulation.}
The Levin--Boyles / Shi--Li model proposes a car following model incorporating driver reaction time. Let $M$ be the set of classes, $\rho_m$ the density of class $m$, and $\rho=\sum_{m\in M}\rho_m$ the total density. Define the class proportion $\alpha_m:=\rho_m/\rho$. The common speed is given as follows:
\begin{align}
u(\rho_1,\ldots,\rho_{|M|})
&=\min\left\{
u^f,\;
\frac{q^{\max}(\alpha_1,\ldots,\alpha_{|M|})}{\rho},\;
w(\alpha_1,\ldots,\alpha_{|M|})\frac{\rho^{\mathrm{J}}-\rho}{\rho}
\right\}, \label{eq:LB_original_u}\\
q^{\max}(\alpha)
&=u^f\frac{1}{u^f\sum_{m\in M}\alpha_m\Delta t_m+\ell}, \label{eq:LB_original_qmax}\\
w(\alpha)
&=\frac{\ell}{\sum_{m\in M}\alpha_m\Delta t_m}, \label{eq:LB_original_w}
\end{align}
where $u^f$ is the free-flow speed, $\rho^{\mathrm{J}}$ is the jam density, $\Delta t_m$ is the reaction time of class $m$, and $\ell$ is the effective vehicle length.

In what follows, we specialize to two classes ($i$ and $j$), with $\rho=\rho_i+\rho_j$, $\alpha_i=\rho_i/\rho$, and $\alpha_j=\rho_j/\rho$.

\paragraph{Decomposition under the proposed framework.}
Since this model defines a single common speed rather than class-specific speed functions, we introduce an explicit mapping rule to embed it into the proposed decomposition: for each class $i$, we use its single-class triangular diagram as a reference and define $\rho_i^{\mathrm{per}}$ such that
\begin{equation}
u_i(\rho_i^{\mathrm{per}})=u(\rho_i,\rho_j),
\label{eq:LB_mapping_rule}
\end{equation}

(i) Free-flow regime.
When $u(\rho_i,\rho_j)=u^f$, the mapping \eqref{eq:LB_mapping_rule} is not unique. To keep the decomposition well-defined, we adopt the convention
\begin{equation}
\rho_i^{\mathrm{per}}:=\rho_i^c:=\frac{1}{u^f\Delta t_i+\ell},
\qquad \text{whenever } u(\rho_i,\rho_j)=u^f.
\label{eq:LB_freeflow_convention}
\end{equation}
Then the decomposition variables follow directly from
$\rho_i^{\mathrm{per}}=\rho_i+\rho_{ji}^{\mathrm{fric}}=\rho_i+\rho_j-\rho_{ji}^{\mathrm{perm}}$:
\begin{equation}
\rho_{ji}^{\mathrm{fric}}=\rho_i^c-\rho_i,
\qquad
\rho_{ji}^{\mathrm{perm}}=\rho_i+\rho_j-\rho_i^c.
\label{eq:LB_freeflow_decomp}
\end{equation}

(ii) Congested regime.
When the wave-limited term is active in \eqref{eq:LB_original_u}, we have
\begin{equation}
u(\rho_i,\rho_j)=w(\alpha)\frac{\rho^{\mathrm{jam}}-\rho}{\rho},
\qquad
w(\alpha)=\frac{\ell}{\alpha_i\Delta t_i+\alpha_j\Delta t_j}.
\label{eq:LB_congested_speed}
\end{equation}
Under the reference triangular diagram of class $i$, $u_i(\rho_i^{\mathrm{per}})=w_i(\rho^{\mathrm{jam}}-\rho_i^{\mathrm{per}})/\rho_i^{\mathrm{per}}$.
Equating this with \eqref{eq:LB_congested_speed} gives
\begin{equation}
\rho_i^{\mathrm{per}}
=\frac{\rho^{\mathrm{jam}}}{1+\dfrac{w_i}{w(\alpha)}\dfrac{\rho}{\rho^{\mathrm{jam}}-\rho}}
=
\frac{\rho_i\Delta t_i+\rho_j\Delta t_j}{\Delta t_i+\rho_j\ell\left(\Delta t_j-\Delta t_i\right)}.
\label{eq:LB_congested_rhop}
\end{equation}
The corresponding friction and permeability terms are then
\begin{align}
\rho_{ji}^{\mathrm{fric}}&=\frac{\rho_j\Delta t_j-\left(\Delta t_j-\Delta t_i\right)\ell\rho_i\rho_j}{\Delta t_i+\rho_j\ell\left(\Delta t_j-\Delta t_i\right)},\\
\rho_{ji}^{\mathrm{perm}}&=\frac{\rho_j\left(\Delta t_j-\Delta t_i\right)\left(-1
+\rho_i\ell+\rho_j\ell\right)}{\Delta t_i+\rho_j\ell\left(\Delta t_j-\Delta t_i\right)}.
\label{eq:LB_congested_decomp}
\end{align}

\paragraph{Property diagnosis.}

\noindent\textbf{(i) Free-flow regime.}
When $u(\rho_i,\rho_j)=u^f$, the mapping rule \eqref{eq:LB_mapping_rule} does not uniquely determine $\rho_i^{\mathrm{per}}$ because the free-flow branch of the reference diagram is flat: any density on this branch produces the same speed $u^f$. 
Thus the perceived density is not identifiable from the speed equation alone. To keep the decomposition well defined, we adopt the convention \eqref{eq:LB_freeflow_convention} and fix $\rho_i^{\mathrm{per}}$ at the critical density $\rho_i^c$ whenever $u=u^f$. 
Under this convention, $\rho_i^{\mathrm{per}}$ becomes constant with respect to $(\rho_i,\rho_j)$. 
Consequently, derivative based statement in Property~1 and Property~3 are inactive in this branch.

\begin{equation}
\rho_i^{\mathrm{per}}=\rho_i^c=\frac{1}{u^f\Delta t_i+\ell},
\qquad
\rho_j^{\mathrm{per}}=\rho_j^c=\frac{1}{u^f\Delta t_j+\ell}.
\end{equation}

At this boundary, feasibility of free flow implies
\begin{equation}
\rho_i+\rho_j
=
\frac{1}{u^f(\alpha_i\Delta t_i+\alpha_j\Delta t_j)+\ell}.
\end{equation}

Substituting these expressions yields
\begin{equation}
(\rho_i^{\mathrm{per}}-\rho_{\mathrm{total}})
(\rho_j^{\mathrm{per}}-\rho_{\mathrm{total}})
=
-\frac{(\Delta t_1-\Delta t_2)^2\alpha_1\alpha_2(u^f)^2}
{(u^f\Delta t_1+\ell)(u^f\Delta t_2+\ell)
\left[u^f(\alpha_1\Delta t_1+\alpha_2\Delta t_2)+\ell\right]^2}
<0.
\end{equation}

Therefore, Property~2 holds on the free-flow boundary.

\noindent\textbf{(ii) Congested regime.}
We focus on the congested branch where the wave-limited term in \eqref{eq:LB_original_u} is active. In this regime, the decomposition in \eqref{eq:LB_congested_rhop}--\eqref{eq:LB_congested_decomp} yields an explicit $\rho_i^{\mathrm{per}}$ that is differentiable in $(\rho_i,\rho_j)$, so Properties~1--3 are meaningful to evaluate.

Differentiating \eqref{eq:LB_congested_rhop} gives
\begin{align}
\frac{\partial \rho_i^{\mathrm{per}}}{\partial \rho_i}
&=
\frac{\Delta t_i}{\Delta t_i+(\Delta t_j-\Delta t_i)\ell\rho_j},
\\
\frac{\partial \rho_i^{\mathrm{per}}}{\partial \rho_j}
&=
\frac{\Delta t_i\left[\Delta t_j-(\Delta t_j-\Delta t_i)\ell\rho_i\right]}
{\left[\Delta t_i+(\Delta t_j-\Delta t_i)\ell\rho_j\right]^2}.
\end{align}
For admissible densities $0<\rho_i,\rho_j<1/\ell$ and reaction times $\Delta t_i,\Delta t_j>0, \Delta t_i \neq \Delta t_j$, $\rho_i^{\mathrm{per}}$ is increasing in both $\rho_i$ and $\rho_j$.
By symmetry, the same holds for $\rho_j^{\mathrm{per}}$, so Property~1 is satisfied in the congested regime.

Using $\rho_{\mathrm{total}}=\rho_i+\rho_j$, one can show that
\begin{equation}
(\rho_i^{\mathrm{per}}-\rho_{\mathrm{total}})(\rho_j^{\mathrm{per}}-\rho_{\mathrm{total}})
=
-\frac{(\Delta t_j-\Delta t_i)^2\,\rho_i\rho_j\,\bigl(\ell(\rho_i+\rho_j)-1\bigr)^2}{\Bigl[\Delta t_i+(\Delta t_j-\Delta t_i)\ell\rho_j\Bigr]
\Bigl[\Delta t_j+(\Delta t_i-\Delta t_j)\ell\rho_i\Bigr]},
\label{eq:LB_prop2_product}
\end{equation}
On the admissible domain, we can easily prove $(\rho_i^{\mathrm{per}}-\rho_{\mathrm{total}})(\rho_j^{\mathrm{per}}-\rho_{\mathrm{total}})<0$ , which satisfy Property~2.

Because $\rho_i^{\mathrm{per}}=\rho_i+\rho_{ji}^{\mathrm{fric}}$, we have
\begin{equation}
\frac{\partial \rho_{ji}^{\mathrm{fric}}}{\partial \rho_j}
=
\frac{\partial \rho_i^{\mathrm{per}}}{\partial \rho_j}
=
\frac{\Delta t_i\left[\Delta t_j-(\Delta t_j-\Delta t_i)\ell\rho_i\right]}
{\left[\Delta t_i+(\Delta t_j-\Delta t_i)\ell\rho_j\right]^2}.
\end{equation}
As shown above, the coefficient is state-dependent and can cross unity as $(\rho_i,\rho_j)$ varies.
Indeed, for $\Delta t_j\neq \Delta t_i$, the inequality $\partial \rho_{ji}^{\mathrm{fric}}/\partial \rho_j > 1$ is equivalent to a quadratic condition in $\rho_j$ (for fixed $\rho_i$), and there exist admissible states for which
\begin{equation}
\frac{\partial \rho_{ji}^{\mathrm{fric}}}{\partial \rho_j} > 1
\quad\text{and}\quad
\frac{\partial \rho_{ji}^{\mathrm{fric}}}{\partial \rho_j} < 1
\end{equation}
both occur within the same regime. Therefore, the congested mapping does not preserve the global boundedness/consistency requirement in Property~3: the same vehicle class may be perceived as ``more obstructive'' than the reference class in some traffic states (amplification, $>1$) but ``less obstructive'' in others (dilution, $<1$), which precludes a stable conversion-based interpretation.

\paragraph{Performance indicator.}

This model specifies a single common speed as a function of the total density and class proportions, rather than class-specific speed functions associated with explicit roadway resource shares. Consequently, the model does not admit a two-pipe interpretation with an endogenous road-share variable, and performance indicator is not applicable in general.

Nevertheless, performance indicator can be evaluated in a limiting sense at the critical free-flow boundary, where the common speed equals the free-flow speed
$u^f$ and the perceived density of each class is conventionally fixed at its critical value. Interpreting the critical condition of class~$j$ as imposing a minimum required share
\begin{equation}
p_j^*=\rho_j\left(u^f\Delta t_j+\ell\right),
\end{equation}
the effective-density ratio becomes
\begin{equation}
\rho_{\mathrm{eff}}
=
\frac{\displaystyle \frac{\rho_i}{1-p_j^*}}{\rho_i^{\mathrm{per}}}
=
\frac{\displaystyle \frac{\rho_i}{1-\rho_j(u^f\Delta t_j+\ell)}}
{\displaystyle \frac{1}{u^f\Delta t_i+\ell}}
=1 .
\end{equation}
Thus, performance indicator is satisfied at the critical free-flow boundary for the Levin--Boyles / Shi--Li model. Away from this boundary, the absence of an explicit road-share mechanism precludes a meaningful definition of $p_j^*$ and $\rho_{\mathrm{eff}}$.

\paragraph{Implication.}
The Levin–Boyles / Shi–Li model represents a fundamentally different mechanism for heterogeneous traffic interactions. 
Instead of introducing explicit roadway sharing or class-specific speed relations, the model captures heterogeneity through composition-dependent reaction times, which determine the effective capacity and wave speed of the traffic stream. 
When interpreted under the perceived-density decomposition, the friction and permeability terms arise indirectly from mixture-dependent traffic dynamics rather than from explicit competition for road space between vehicle classes. 
As a result, the friction conversion coefficient becomes state-dependent and may exceed or fall below unity as the traffic state varies, preventing the emergence of a stable conversion structure between vehicle classes. 
This contrasts with models that generate such a structure through endogenous road-space allocation, and explains why the performance indicator based on $p_j^*$ and $\rho_{\mathrm{eff}}$ is generally not applicable to this formulation.

\begin{figure}[htp]
\centering
\includegraphics[width=\textwidth]{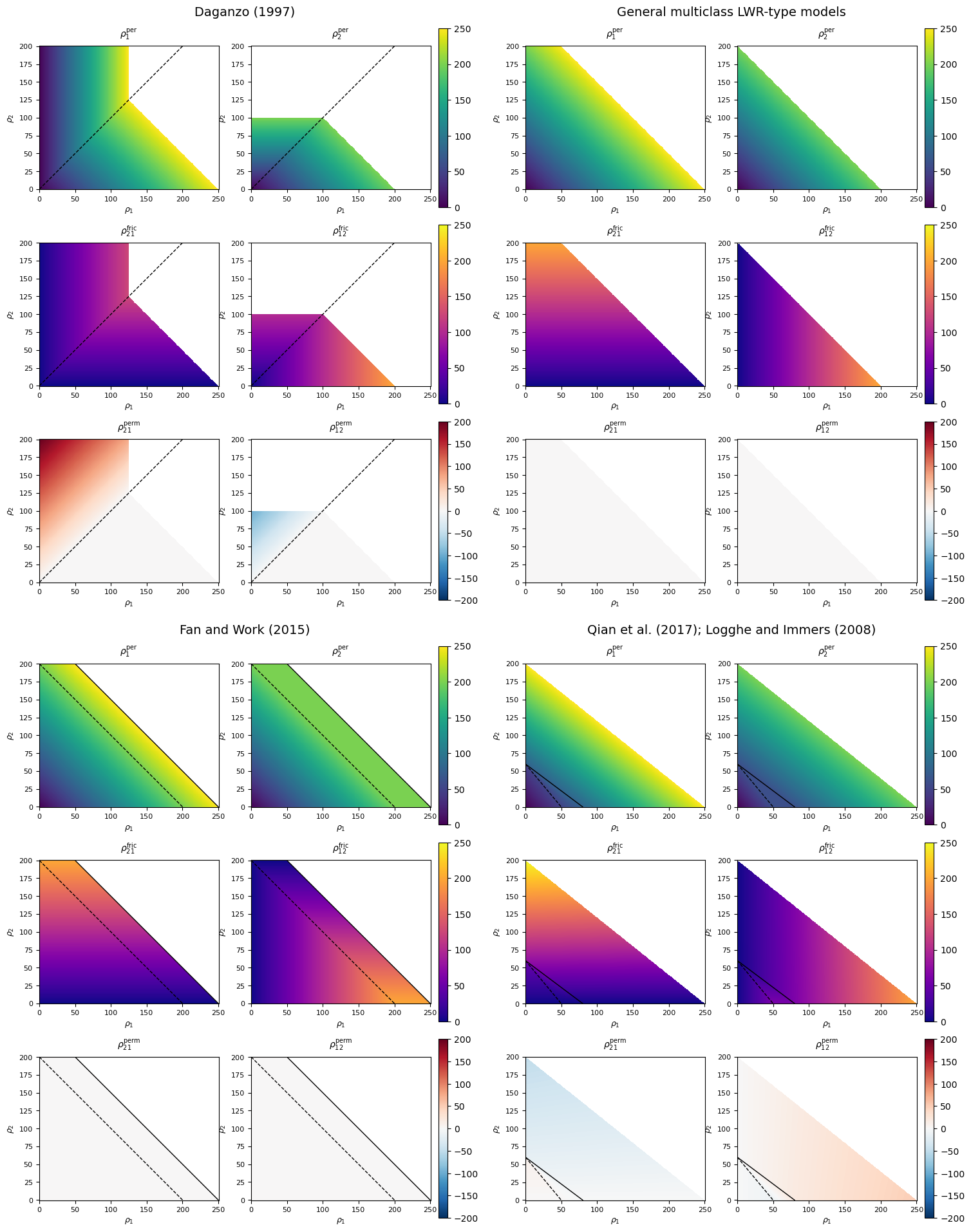}
\caption{Heat-map visualization of perceived density, friction, and permeability in the $(\rho_1,\rho_2)$ density space under different mixed-traffic flow models. (Part I)}
\label{fig:heatmaps}
\end{figure}

\begin{figure}[p]\ContinuedFloat
\centering
\includegraphics[width=\textwidth]{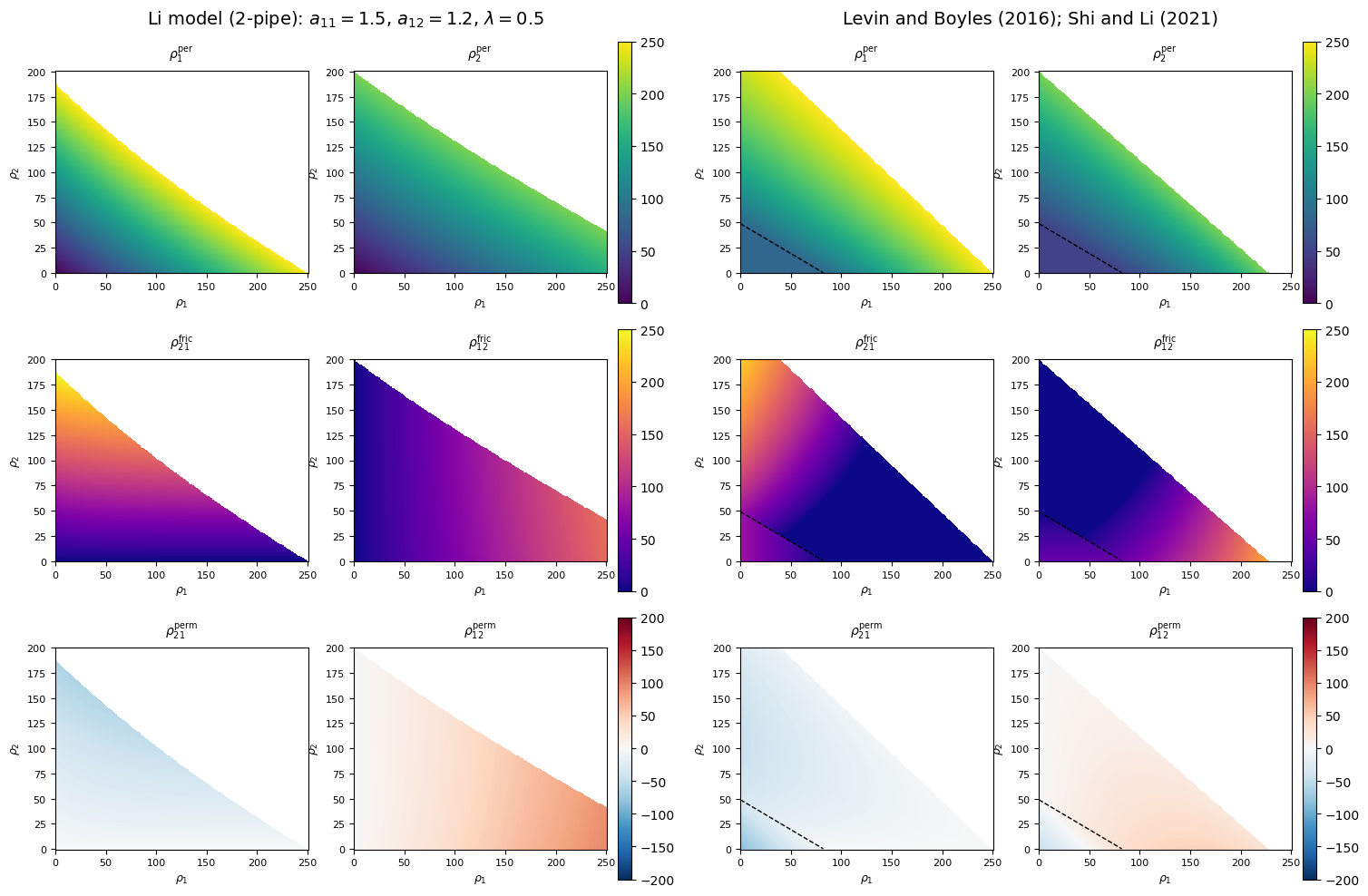}
\caption{Heat-map visualization of perceived density, friction, and permeability in the $(\rho_1,\rho_2)$ density space under different mixed-traffic flow models. (continued)}
\end{figure}

Figure~\ref{fig:heatmaps} presents the decomposition results of all representative mixed traffic flow models. Figure~\ref{fig:heatmaps}(a) illustrates the first four representative formulations, while Figure~\ref{fig:heatmaps}(b) presents the remaining two. The corresponding property-based diagnosis of each model is summarized in Table~\ref{tab:decomposition_total_density}, which provides a systematic comparison of the proposed diagnostic properties and the applicability of the performance indicator.

\newpage

\begingroup
\small
\renewcommand{\arraystretch}{1.25}
\setlength{\tabcolsep}{2pt}

\begin{ThreePartTable}

\begin{TableNotes}[flushleft]
\footnotesize
\item
$\uparrow$ and $\downarrow$ denote nondecreasing and nonincreasing dependence with respect to the indicated variable, respectively; $\circ$ denotes no dependence.
Parameters $\gamma_1,\gamma_2\in(0,1)$ satisfy $\gamma_1+\gamma_2=1$.
The constant $r_2^{m}$ follows \citet{fan_heterogeneous_2015}.
\end{TableNotes}

\begin{tabularx}
    {\textwidth}
    {@{}p{2.5cm}
      l
      >{\raggedright\arraybackslash}X
      *{7}{>{\centering\arraybackslash}p{0.55cm}}
      @{}}

\caption{Property-based evaluation of representative mixed traffic flow models.}
\label{tab:decomposition_total_density}\\

\toprule
\textbf{Study} &
\textbf{Regime} &
\textbf{Formula} &
\textbf{P1} &
\textbf{C1} &
\textbf{P2} &
\textbf{C2} &
\textbf{P3} &
\textbf{C3} &
\textbf{PI} \\
\midrule
\endfirsthead

\multicolumn{10}{@{}l}
{\tablename~\thetable\ (continued)} \\
\toprule
\textbf{Study} &
\textbf{Regime} &
\textbf{Formula} &
\textbf{P1} &
\textbf{C1} &
\textbf{P2} &
\textbf{C2} &
\textbf{P3} &
\textbf{C3} &
\textbf{PI} \\
\midrule
\endhead

\midrule
\multicolumn{10}{r@{}}{\footnotesize Continued on next page} \\
\endfoot

\bottomrule
\insertTableNotes
\endlastfoot


\multicolumn{10}{@{}l}
{\textbf{\citet{daganzo_continuum_1997}}} \\
\addlinespace[4pt]

\textit{1-pipe} &
$\frac{\rho_1}{\gamma_1}>\frac{\rho_2}{\gamma_2},\;
\gamma_1+\gamma_2=1$ &
$\rho_1^{\mathrm{per}}=\rho_1+\rho_2$ & & & & \\
& &
$\rho_{21}^{\mathrm{fric}}=\rho_2$ & & & & \\
& &
$\rho_{21}^{\mathrm{perm}}=0$
& \multirow{2}{*}{$\checkmark$}
& \multirow{2}{*}{$\checkmark$}
& \multirow{2}{*}{$\times$}
& \multirow{2}{*}{$\times$}
& \multirow{2}{*}{$\times$}
& \multirow{2}{*}{$\times$}
& \multirow{2}{*}{--} \\
& &
$\rho_2^{\mathrm{per}}=\rho_1+\rho_2$ & & & & \\
& &
$\rho_{12}^{\mathrm{fric}}=\rho_1$ & & & & \\
& &
$\rho_{12}^{\mathrm{perm}}=0$ & & & & \\

\addlinespace[4pt]

\textit{2-pipe} &
$\frac{\rho_1}{\gamma_1}\le\frac{\rho_2}{\gamma_2},\;
\gamma_1+\gamma_2=1$ &
$\rho_1^{\mathrm{per}}=\frac{\rho_1}{\gamma_1}$ & & & & \\
& &
$\rho_{21}^{\mathrm{fric}}
=\big(\frac{1}{\gamma_1}-1\big)\rho_1$ & & & & \\
& &
$\rho_{21}^{\mathrm{perm}}
=\rho_2+\big(1-\frac{1}{\gamma_1}\big)\rho_1$
& \multirow{2}{*}{$\times$}
& \multirow{2}{*}{$\times$}
& \multirow{2}{*}{$\checkmark$}
& \multirow{2}{*}{$\checkmark$}
& \multirow{2}{*}{$\times$}
& \multirow{2}{*}{$\times$}
& \multirow{2}{*}{--} \\
& &
$\rho_2^{\mathrm{per}}=\frac{\rho_2}{\gamma_2}$ & & & & \\
& &
$\rho_{12}^{\mathrm{fric}}
=\big(\frac{1}{\gamma_2}-1\big)\rho_2$ & & & & \\
& &
$\rho_{12}^{\mathrm{perm}}
=\rho_1+\big(1-\frac{1}{\gamma_2}\big)\rho_2$ & & & & \\

\addlinespace[4pt]
\multicolumn{10}{@{}l}
{\textbf{\citet{wong_multi-class_2002}; \citet{jin_multicommodity_2004};
\citet{ngoduy_multiclass_2007}; \citet{van_lint_fastlane_2008}}} \\
\addlinespace[4pt]

& &
$\rho_1^{\mathrm{per}}=\rho_1+\rho_2$ & & & & \\
& &
$\rho_{21}^{\mathrm{fric}}=\rho_2$ & & & & \\
& &
$\rho_{21}^{\mathrm{perm}}=0$
& \multirow{2}{*}{$\checkmark$}
& \multirow{2}{*}{$\checkmark$}
& \multirow{2}{*}{$\times$}
& \multirow{2}{*}{$\times$}
& \multirow{2}{*}{$\times$}
& \multirow{2}{*}{$\times$}
& \multirow{2}{*}{--} \\
& &
$\rho_2^{\mathrm{per}}=\rho_1+\rho_2$ & & & & \\
& &
$\rho_{12}^{\mathrm{fric}}=\rho_1$ & & & & \\
& &
$\rho_{12}^{\mathrm{perm}}=0$ & & & & \\

\addlinespace[4pt]
\multicolumn{10}{@{}l}
{\textbf{\citet{fan_heterogeneous_2015}}} \\
\addlinespace[4pt]

\textit{Noncreeping} &
$0<\rho_1+\rho_2<r_2^m$ &
$\rho_1^{\mathrm{per}}=\rho_1+\rho_2$ & & & & \\
& &
$\rho_{21}^{\mathrm{fric}}=\rho_2$ & & & & \\
& &
$\rho_{21}^{\mathrm{perm}}=0$
& \multirow{2}{*}{$\checkmark$}
& \multirow{2}{*}{$\checkmark$}
& \multirow{2}{*}{$\times$}
& \multirow{2}{*}{$\times$}
& \multirow{2}{*}{$\times$}
& \multirow{2}{*}{$\times$}
& \multirow{2}{*}{--} \\
& &
$\rho_2^{\mathrm{per}}=\rho_1+\rho_2$ & & & & \\
& &
$\rho_{12}^{\mathrm{fric}}=\rho_1$ & & & & \\
& &
$\rho_{12}^{\mathrm{perm}}=0$ & & & & \\

\addlinespace[4pt]

\textit{Creeping} &
$r_2^m\le\rho_1+\rho_2\le r_1^m$ &
$\rho_1^{\mathrm{per}}=\rho_1+\rho_2$ & & & & \\
& &
$\rho_{21}^{\mathrm{fric}}=\rho_2$ & & & & \\
& &
$\rho_{21}^{\mathrm{perm}}=0$
& --
& --
& $\times$
& $\times$
& $\times$
& $\times$
& -- \\
& &
$\rho_2^{\mathrm{per}}=\rho_2^J$ & & & & \\
& &
$\rho_{12}^{\mathrm{fric}}=\rho_2^J-\rho_2$ & & & & \\
& &
$\rho_{12}^{\mathrm{perm}}=0$ & & & & \\

\addlinespace[4pt]
\multicolumn{10}{@{}l}
{\textbf{\citet{sean_qian_modeling_2017}; \citet{logghe_multi-class_2008}}} \\
\addlinespace[4pt]


\textit{Free-flow} &
$\rho_1^{\mathrm{per}}\le\rho_1^{c},\;
\rho_2^{\mathrm{per}}\le\rho_2^{c}$ &
$\rho_1^{\mathrm{per}}
=\rho_1+\rho_2\frac{\rho_1^{c}}{\rho_2^{c}}$ & & & & \\
& &
$\rho_{21}^{\mathrm{fric}}
=\rho_2\frac{\rho_1^{c}}{\rho_2^{c}}$ & & & & \\
& &
$\rho_{21}^{\mathrm{perm}}
=\left(1-\frac{\rho_1^{c}}{\rho_2^{c}}\right)\rho_2$
& \multirow{2}{*}{$\checkmark$}
& \multirow{2}{*}{$\checkmark$}
& \multirow{2}{*}{$\checkmark$}
& \multirow{2}{*}{$\checkmark$}
& \multirow{2}{*}{$\checkmark$}
& \multirow{2}{*}{$\checkmark$}
& \multirow{2}{*}{$\checkmark$} \\
& &
$\rho_2^{\mathrm{per}}
=\rho_2+\rho_1\frac{\rho_2^{c}}{\rho_1^{c}}$ & & & & \\
& &
$\rho_{12}^{\mathrm{fric}}
=\rho_1\frac{\rho_2^{c}}{\rho_1^{c}}$ & & & & \\
& &
$\rho_{12}^{\mathrm{perm}}
=\left(1-\frac{\rho_2^{c}}{\rho_1^{c}}\right)\rho_1$ & & & & \\

\addlinespace[4pt]


\textit{Semi-congested} &
$\rho_1^{\mathrm{per}}\le\rho_1^{N},\;
\rho_2^{\mathrm{per}}=\rho_2^{c}$ &
$\rho_1^{\mathrm{per}}
=\frac{\rho_1\rho_2^{c}}{\rho_2^{c}-\rho_2}$ & & & & \\
& &
$\rho_{21}^{\mathrm{fric}}
=\frac{\rho_1\rho_2}{\rho_2^{c}-\rho_2}$ & & & & \\
& &
$\rho_{21}^{\mathrm{perm}}
=\rho_2\left(1-\frac{\rho_1}{\rho_2^{c}-\rho_2}\right)$
& \multirow{2}{*}{$\times$}
& \multirow{2}{*}{$\times$}
& \multirow{2}{*}{$\checkmark$}
& \multirow{2}{*}{$\checkmark$}
& \multirow{2}{*}{$\times$}
& \multirow{2}{*}{$\times$}
& \multirow{2}{*}{--} \\
& &
$\rho_2^{\mathrm{per}}=\rho_2^{c}$ & & & & \\
& &
$\rho_{12}^{\mathrm{fric}}
=\rho_2^{c}-\rho_2$ & & & & \\
& &
$\rho_{12}^{\mathrm{perm}}
=\rho_1+\rho_2-\rho_2^{c}$ & & & & \\

\addlinespace[4pt]


\textit{Fully-congested} &
$\rho_1^{\mathrm{per}}>\rho_1^{N},\;
\rho_2^{\mathrm{per}}>\rho_2^{c}$ &
$\rho_1^{\mathrm{per}}
=\frac{\rho_1}{\alpha_1}$ & & & & \\
& &
$\rho_{21}^{\mathrm{fric}}
=\left(\frac{1}{\alpha_1}-1\right)\rho_1$ & & & & \\
& &
$\rho_{21}^{\mathrm{perm}}
=\rho_2+\left(1-\frac{1}{\alpha_1}\right)\rho_1$
& \multirow{2}{*}{$\checkmark$}
& \multirow{2}{*}{$\checkmark$}
& \multirow{2}{*}{$\checkmark$}
& \multirow{2}{*}{$\checkmark$}
& \multirow{2}{*}{$\times$}
& \multirow{2}{*}{$\times$}
& \multirow{2}{*}{--} \\
& &
$\rho_2^{\mathrm{per}}
=\frac{\rho_2}{\alpha_2}$ & & & & \\
& &
$\rho_{12}^{\mathrm{fric}}
=\left(\frac{1}{\alpha_2}-1\right)\rho_2$ & & & & \\
& &
$\rho_{12}^{\mathrm{perm}}
=\rho_1+\left(1-\frac{1}{\alpha_2}\right)\rho_2$ & & & & \\

\addlinespace[4pt]


\multicolumn{10}{@{}l}
{\textbf{\citet{li_equilibrium_2022}}} \\
\addlinespace[4pt]

& \textit{$p_1+p_2\le 1$} &
$\rho_1^{\mathrm{per}}=\frac{\rho_1}{p_1}$ & & & & \\
& &
$\rho_{21}^{\mathrm{fric}}
=\left(\frac{1}{p_1}-1\right)\rho_1$ & & & & \\
& &
$\rho_{21}^{\mathrm{perm}}
=\rho_2+\left(1-\frac{1}{p_1}\right)\rho_1$
& \multirow{2}{*}{$\checkmark$}
& \multirow{2}{*}{$\checkmark$}
& \multirow{2}{*}{$\checkmark$}
& \multirow{2}{*}{$\checkmark$}
& \multirow{2}{*}{$\checkmark$}
& \multirow{2}{*}{$\checkmark$}
& \multirow{2}{*}{$\checkmark$} \\
& &
$\rho_2^{\mathrm{per}}=\frac{\rho_2}{p_2}$ & & & & \\
& &
$\rho_{12}^{\mathrm{fric}}
=\left(\frac{1}{p_2}-1\right)\rho_2$ & & & & \\
& &
$\rho_{12}^{\mathrm{perm}}
=\rho_1+\left(1-\frac{1}{p_2}\right)\rho_2$ & & & & \\

\addlinespace[4pt]

& \textit{$p_1+p_2>1$} &
$\rho_1^{\mathrm{per}}=\frac{\rho_1}{p_1^*}$ & & & & \\
& &
$\rho_{21}^{\mathrm{fric}}
=\rho_1\left(\frac{1}{p_1^*}-1\right)$ & & & & \\
& &
$\rho_{21}^{\mathrm{perm}}
=\rho_1\left(1-\frac{1}{p_1^*}\right)+\rho_2$
& \multirow{2}{*}{$\checkmark$}
& \multirow{2}{*}{$\checkmark$}
& \multirow{2}{*}{$\checkmark$}
& \multirow{2}{*}{$\checkmark$}
& \multirow{2}{*}{$\checkmark$}
& \multirow{2}{*}{$\checkmark$}
& \multirow{2}{*}{--} \\
& &
$\rho_2^{\mathrm{per}}=\frac{\rho_2}{p_2^*}$ & & & & \\
& &
$\rho_{12}^{\mathrm{fric}}
=\rho_2\left(\frac{1}{p_2^*}-1\right)$ & & & & \\
& &
$\rho_{12}^{\mathrm{perm}}
=\rho_2\left(1-\frac{1}{p_2^*}\right)+\rho_1$ & & & & \\

\addlinespace[4pt]


\multicolumn{10}{@{}l}
{\textbf{\citet{levin_multiclass_2016}; \citet{shi_constructing_2021}}} \\
\addlinespace[4pt]


\textit{Free-flow} &
$\rho \le
\frac{1}{
u^f\left(\frac{\rho_1}{\rho}\Delta t_1
+\frac{\rho_2}{\rho}\Delta t_2\right)+l}$ &
$\rho_1^{\mathrm{per}}=\frac{1}{u^f\Delta t_1+l}$ & & & & \\
& $\rho=\rho_1+\rho_2$ &
$\rho_{21}^{\mathrm{fric}}
=\frac{1}{u^f\Delta t_1+l}-\rho_1$ & & & & \\
& &
$\rho_{21}^{\mathrm{perm}}
=\rho_1+\rho_2-\frac{1}{u^f\Delta t_1+l}$
& \multirow{2}{*}{--}
& \multirow{2}{*}{--}
& \multirow{2}{*}{--}
& \multirow{2}{*}{--}
& \multirow{2}{*}{--}
& \multirow{2}{*}{--}
& \multirow{2}{*}{$\checkmark$} \\
& &
$\rho_2^{\mathrm{per}}=\frac{1}{u^f\Delta t_2+l}$ & & & & \\
& &
$\rho_{12}^{\mathrm{fric}}
=\frac{1}{u^f\Delta t_2+l}-\rho_2$ & & & & \\
& &
$\rho_{12}^{\mathrm{perm}}
=\rho_1+\rho_2-\frac{1}{u^f\Delta t_2+l}$ & & & & \\

\addlinespace[4pt]


\textit{Congested} &
$\rho >
\frac{1}{
u^f\left(\frac{\rho_1}{\rho}\Delta t_1
+\frac{\rho_2}{\rho}\Delta t_2\right)+l}$ &
$\rho_1^{\mathrm{per}}
=\frac{\rho_1\Delta t_1+\rho_2\Delta t_2}
{\Delta t_1+\rho_2l(\Delta t_2-\Delta t_1)}$ & & & & \\
& &
$\rho_{21}^{\mathrm{fric}}
=\frac{\rho_2\Delta t_2-(\Delta t_2-\Delta t_1)l\rho_2\rho_1}
{\Delta t_1+(\Delta t_2-\Delta t_1)l\rho_2}
-\rho_1$ & & & & \\
& &
$\rho_{21}^{\mathrm{perm}}
=\frac{\rho_2(\Delta t_2-\Delta t_1)(-1+\rho_1l+\rho_2l)}
{\Delta t_1+\rho_2l(\Delta t_2-\Delta t_1)}$
& \multirow{2}{*}{$\checkmark$}
& \multirow{2}{*}{$\checkmark$}
& \multirow{2}{*}{$\checkmark$}
& \multirow{2}{*}{$\checkmark$}
& \multirow{2}{*}{$\times$}
& \multirow{2}{*}{$\times$}
& \multirow{2}{*}{--} \\

\addlinespace[4pt]

& &
$\rho_2^{\mathrm{per}}
=\frac{\rho_2\Delta t_2+\rho_1\Delta t_1}
{\Delta t_2+\rho_1l(\Delta t_1-\Delta t_2)}$ & & & & \\
& &
$\rho_{12}^{\mathrm{fric}}
=\frac{\rho_1\Delta t_1-(\Delta t_1-\Delta t_2)l\rho_1\rho_2}
{\Delta t_2+(\Delta t_1-\Delta t_2)l\rho_1}
-\rho_2$ & & & & \\
& &
$\rho_{12}^{\mathrm{perm}}
=\frac{\rho_1(\Delta t_1-\Delta t_2)(-1+\rho_2l+\rho_1l)}
{\Delta t_2+\rho_1l(\Delta t_1-\Delta t_2)}$ & & & & \\
\addlinespace[4pt]
\end{tabularx}
\end{ThreePartTable}
\endgroup

\section{Conclusion}\label{sec:concl}

In this paper, we propose a unified analytical framework for reconstructing and interpreting heterogeneous agent interactions in mixed traffic flow. This framework is based on the concept of perceived density and decomposition of it as the sum of physical density and two interaction components, friction and permeability, which respectively capture the obstructive and facilitating effects between different vehicle classes. This representation establishes an explicit analytical link between microscopic interaction mechanisms and macroscopic equilibrium relationships. Building upon this representation, we formulate a set of qualitative properties that characterize physically and behaviorally meaningful heterogeneous interactions and develop a performance indicator that connects the perceived-density representation with endogenous roadway resource allocation. Together, these components provide a unified analytical basis for interpreting, comparing, and evaluating heterogeneous traffic flow models.

Applying the proposed framework to representative mixed traffic flow models enables their heterogeneous interaction assumptions to be interpreted within a common analytical representation. Our analysis not only reveals the implicit behavioral assumptions and microscopic interaction mechanisms embedded in different models, but also uncovers structural limitations underlying existing formulations and establishes their connections at both microscopic and macroscopic levels. These findings demonstrate that seemingly different mixed traffic flow models can be understood from a unified perspective. This finding helps to clarify how microscopic heterogeneous interactions shape macroscopic traffic dynamics in mixed traffic.


The proposed framework offers a theoretical foundation for the development of future macroscopic traffic models with improved physical interpretability, behavioral consistency, and interaction-aware formulations. We envision two topics as future works. First, empirical validation using trajectory or detector data could be conducted to quantify friction and permeability in real mixed-traffic environments. Second, the proposed framework may facilitate the development of interaction-aware modeling and control strategies for emerging connected and automated traffic systems, where heterogeneous interactions are expected to play an increasingly important role.

\section*{Acknowledgement}
This research was funded by National Science Foundation grant \# 2437982, ``EAGER: Collaborative Research: Fostering Collective Rationality Among Self-Interested Agents to Improve Design and Efficiency of Mixed Autonomy Networks and Infrastructure Systems'', and PacTrans small project, ``Lane-free Multi-agent Reinforcement Learning-based Control of Mixed Autonomy Traffic''.

\bibliographystyle{elsarticle-harv}
\bibliography{references}

\newpage
\appendix
\section{Detailed analysis for the fully congested regime of the Qian et al. (2017) and Logghe and Immers (2008) model}
\label{app:qian_fully}

This appendix provides the detailed derivations used in the verification of Properties~1--3 for the fully congested regime of the model discussed in Section~4.4.

\subsection*{Property 1: monotonicity of perceived density}

In the fully congested regime, the perceived density of class $i$ is
\begin{equation}
\rho_i^{\mathrm{per}}
=
\frac{\rho_j^J w_j/\rho_j + \rho_i^J w_i/\rho_i}
{w_i-w_j+\rho_j^J w_j/\rho_j}\rho_i .
\end{equation}

Multiplying numerator and denominator by $\rho_j$ gives a more convenient form
\begin{equation}
\rho_i^{\mathrm{per}}
=
\frac{\rho_j^J w_j\rho_i + \rho_i^J w_i\rho_j}
{(w_i-w_j)\rho_j+\rho_j^J w_j}.
\label{eq:perceived_rewrite}
\end{equation}

Let
\[
D=(w_i-w_j)\rho_j+\rho_j^J w_j .
\]

Then
\[
\rho_i^{\mathrm{per}}
=
\frac{\rho_j^J w_j\rho_i + \rho_i^J w_i\rho_j}{D}.
\]

Differentiating \eqref{eq:perceived_rewrite} with respect to $\rho_i$ yields
\begin{align}
\frac{\partial \rho_i^{\mathrm{per}}}{\partial \rho_i}
&=
\frac{\rho_j^J w_j}{D}.
\end{align}

Since $w_j>0$, $\rho_j^J>0$, and $D>0$, it follows that
\[
\frac{\partial \rho_i^{\mathrm{per}}}{\partial \rho_i}>0 .
\]

Next differentiate with respect to $\rho_j$. Using the quotient rule,
\begin{align}
\frac{\partial \rho_i^{\mathrm{per}}}{\partial \rho_j}
&=
\frac{\rho_i^J w_i D
-(\rho_j^J w_j\rho_i+\rho_i^J w_i\rho_j)(w_i-w_j)}
{D^2}.
\end{align}

Substituting $D=(w_i-w_j)\rho_j+\rho_j^J w_j$ and simplifying gives
\begin{align}
\frac{\partial \rho_i^{\mathrm{per}}}{\partial \rho_j}
&=
\frac{\rho_i^J\rho_j^J w_i w_j
-(w_i-w_j)\rho_i\rho_j^J w_j}
{\bigl((w_i-w_j)\rho_j+\rho_j^J w_j\bigr)^2}.
\end{align}

The denominator is positive.  
For densities within the admissible range $0<\rho_i<\rho_i^J$, the numerator remains positive, implying
\[
\frac{\partial \rho_i^{\mathrm{per}}}{\partial \rho_j}>0 .
\]

Therefore, the perceived density increases with both $\rho_i$ and $\rho_j$, and Property~1 holds in the fully congested regime.

\subsection*{Property 2: opposite deviations from total density}

Recall that $\rho_{\mathrm{total}}=\rho_i+\rho_j$.  
Using the representation of perceived densities, one can express
\[
\rho_i^{\mathrm{per}}-\rho_{\mathrm{total}}
=
\frac{\rho_i\alpha_j-\rho_j\alpha_i}{\alpha_i},
\qquad
\rho_j^{\mathrm{per}}-\rho_{\mathrm{total}}
=
-\frac{\rho_i\alpha_j-\rho_j\alpha_i}{\alpha_j},
\]
where $\alpha_i$ and $\alpha_j$ satisfy $\alpha_i+\alpha_j=1$.

Multiplying the two expressions gives
\begin{align}
(\rho_i^{\mathrm{per}}-\rho_{\mathrm{total}})
(\rho_j^{\mathrm{per}}-\rho_{\mathrm{total}})
=
-\frac{(\rho_i\alpha_j-\rho_j\alpha_i)^2}{\alpha_i\alpha_j}.
\end{align}

Since $\alpha_i>0$ and $\alpha_j>0$, the right-hand side is strictly negative except on the boundary $\rho_i\alpha_j=\rho_j\alpha_i$. Hence
\[
(\rho_i^{\mathrm{per}}-\rho_{\mathrm{total}})
(\rho_j^{\mathrm{per}}-\rho_{\mathrm{total}})<0
\]
for almost all admissible states.

Therefore Property~2 holds generically in the fully congested regime.

\subsection*{Property 3: behavior of the friction conversion coefficient}

The friction contribution from class $j$ to class $i$ can be written as
\begin{equation}
\rho_{ji}^{\mathrm{fric}}
=
\frac{\rho_i^J w_i/\rho_i - w_i + w_j}
{w_i-w_j+\rho_j^J w_j/\rho_j}\rho_i .
\end{equation}

Rearranging gives a simpler form
\begin{equation}
\rho_{ji}^{\mathrm{fric}}
=
\frac{\bigl(\rho_i^J w_i-(w_i-w_j)\rho_i\bigr)\rho_j}
{(w_i-w_j)\rho_j+\rho_j^J w_j}.
\end{equation}

Differentiating with respect to $\rho_j$ yields
\begin{equation}
\frac{\partial \rho_{ji}^{\mathrm{fric}}}{\partial \rho_j}
=
\frac{\bigl(\rho_i^J w_i-(w_i-w_j)\rho_i\bigr)\rho_j^J w_j}
{\bigl((w_i-w_j)\rho_j+\rho_j^J w_j\bigr)^2}.
\end{equation}

Let
\[
A=\rho_i^J w_i-(w_i-w_j)\rho_i .
\]

Then
\[
\frac{\partial \rho_{ji}^{\mathrm{fric}}}{\partial \rho_j}
=
\frac{A\rho_j^J w_j}{\bigl((w_i-w_j)\rho_j+\rho_j^J w_j\bigr)^2}.
\]

Under the model assumption $w_i>w_j$, the denominator increases monotonically with $\rho_j$, implying that the derivative decreases monotonically with $\rho_j$.

Setting the derivative equal to one gives the threshold
\begin{equation}
\rho_j^\star
=
\frac{-\rho_j^J w_j+\sqrt{\rho_j^J w_jA}}{w_i-w_j}.
\end{equation}

For parameters satisfying
\begin{equation}
A>\rho_j^J w_j,
\qquad
A<\rho_j^J\frac{w_i^2}{w_j},
\end{equation}
one has $\rho_j^\star\in(0,\rho_j^J)$. In that case
\begin{equation}
\frac{\partial \rho_{ji}^{\mathrm{fric}}}{\partial \rho_j}>1
\quad \text{for } \rho_j<\rho_j^\star,
\qquad
\frac{\partial \rho_{ji}^{\mathrm{fric}}}{\partial \rho_j}<1
\quad \text{for } \rho_j>\rho_j^\star .
\end{equation}

Thus the conversion coefficient crosses unity as $\rho_j$ varies. Consequently, the implied conversion factor between the two vehicle classes depends on the traffic state and may be either larger or smaller than one, preventing a consistent conversion-based interpretation. This confirms that Property~3 does not generally hold in the fully congested regime.

\section{Detailed Derivations for Li et al. (2022)}
\subsection{Case 1}
\subsubsection{Proof of Property 1 in the 2-pipe regime}
\label{app:Li_case1_P1}
In this appendix, we verify that the perceived densities
$\rho_1^{\mathrm{per}}$ and $\rho_2^{\mathrm{per}}$ are monotonically
increasing in both $\rho_1$ and $\rho_2$ under the parameter setting
$a_{11}>a_{12}>a_{21}=a_{22}=1$.

\paragraph{Step 1: General formulation.}

Under the surplus-splitting policy, the perceived densities in the
2-pipe regime are given by
\begin{align}
\rho_1^{\mathrm{per}}
&=
\frac{\rho_1}{
\lambda
+(1-\lambda)\dfrac{\rho_1(\rho_1+\rho_2)}
{a_{11}\left(\sum_{k=1}^{2}\sum_{\ell=1}^{2}\rho_k\rho_\ell/a_{k\ell}\right)}
-\lambda\dfrac{\rho_2(\rho_1+\rho_2)}
{a_{22}\left(\sum_{k=1}^{2}\sum_{\ell=1}^{2}\rho_k\rho_\ell/a_{k\ell}\right)}
},
\label{eq:rho1per_2pipe}
\\[4pt]
\rho_2^{\mathrm{per}}
&=
\frac{\rho_2}{
1-\lambda
+\lambda\dfrac{\rho_2(\rho_1+\rho_2)}
{a_{22}\left(\sum_{k=1}^{2}\sum_{\ell=1}^{2}\rho_k\rho_\ell/a_{k\ell}\right)}
-(1-\lambda)\dfrac{\rho_1(\rho_1+\rho_2)}
{a_{11}\left(\sum_{k=1}^{2}\sum_{\ell=1}^{2}\rho_k\rho_\ell/a_{k\ell}\right)}
}.
\label{eq:rho2per_2pipe}
\end{align}

\paragraph{Step 2: Simplified expressions.}

Substituting $a_{21}=a_{22}=1$ and simplifying the above expressions,
we obtain
\begin{equation}
\rho_1^{\mathrm{per}}
=
\frac{
a_{12}\rho_1^2+a_{11}(a_{12}+1)\rho_1\rho_2+a_{11}a_{12}\rho_2^2
}{
a_{12}\rho_1+\bigl[a_{12}+\lambda(a_{11}-a_{12})\bigr]\rho_2
},
\end{equation}

\begin{equation}
\rho_2^{\mathrm{per}}
=
\frac{
a_{12}\rho_1^2+a_{11}(a_{12}+1)\rho_1\rho_2+a_{11}a_{12}\rho_2^2
}{
\bigl[a_{11}a_{12}+(1-\lambda)(a_{11}-a_{12})\bigr]\rho_1+a_{11}a_{12}\rho_2
}.
\end{equation}

\paragraph{Step 3: Partial derivatives.}

We next compute the partial derivatives of $\rho_i^{\mathrm{per}}$
with respect to $\rho_1$ and $\rho_2$.

For class~1, we obtain
\begin{equation}
\frac{\partial \rho_1^{\mathrm{per}}}{\partial \rho_1}
=
\frac{
a_{12}^2\rho_1^2
+2a_{12}[a_{12}+\lambda(a_{11}-a_{12})]\rho_1\rho_2
+a_{11}\Bigl[a_{12}+\lambda(a_{12}+1)(a_{11}-a_{12})\Bigr]\rho_2^2
}{
\Bigl(a_{12}\rho_1+[a_{12}+\lambda(a_{11}-a_{12})]\rho_2\Bigr)^2
},
\end{equation}

\begin{equation}
\frac{\partial \rho_1^{\text{per}}}{\partial \rho_2}
=
\frac{a_{12} \left(
\left[ a_{11} a_{12} + (1 - \lambda)(a_{11} - a_{12}) \right] \rho_1^2
+ 2 a_{11} a_{12} \rho_1 \rho_2
+ a_{11} \left[ a_{12} + \lambda (a_{11} - a_{12}) \right] \rho_2^2
\right)}
{\left[ a_{12} \rho_1 + \left[ a_{12} + \lambda (a_{11} - a_{12}) \right] \rho_2 \right]^2}.
\end{equation}

For class~2, we obtain
\begin{equation}
\frac{\partial \rho_2^{\text{per}}}{\partial \rho_1}
=
\frac{
a_{12} \bigl[ a_{11}a_{12}+(1-\lambda)(a_{11}-a_{12}) \bigr] \rho_1^2
+ 2a_{11}a_{12}^2\rho_1\rho_2
+ a_{11}a_{12} \bigl[ a_{12} + \lambda(a_{11}-a_{12}) \bigr] \rho_2^2
}{
\Bigl( \bigl[a_{11}a_{12}+(1-\lambda)(a_{11}-a_{12})\bigr]\rho_1+a_{11}a_{12}\rho_2 \Bigr)^2
},
\end{equation}

\begin{equation}
\frac{\partial \rho_2^{\mathrm{per}}}{\partial \rho_2}
=
\frac{
a_{11}
\begin{aligned}[t]
\Bigl[
&\Bigl(
a_{12}\left(a_{11}a_{12}+a_{11}-a_{12}\right)
+(1-\lambda)(a_{12}+1)(a_{11}-a_{12})
\Bigr)\rho_1^2 \\
&+2a_{12}
\Bigl[
a_{11}a_{12}
+(1-\lambda)(a_{11}-a_{12})
\Bigr]\rho_1\rho_2 
+a_{11}a_{12}^2\rho_2^2
\Bigr]
\end{aligned}
}{
\Bigl(
[a_{11}a_{12}
+(1-\lambda)(a_{11}-a_{12})]\rho_1
+a_{11}a_{12}\rho_2
\Bigr)^2
}.
\end{equation}
\paragraph{Step 4: Sign analysis.}

Observe that all denominators are squares of linear combinations of
$\rho_1$ and $\rho_2$, and are therefore strictly positive for
$\rho_1,\rho_2>0$.

For the numerators, under the parameter conditions
\[
0<\lambda<1, \qquad a_{11}>a_{12}>1,
\]
all coefficients of $\rho_1^2$, $\rho_1\rho_2$, and $\rho_2^2$ are
strictly positive. Hence, all numerators are strictly positive.

Therefore, all four partial derivatives satisfy
\[
\frac{\partial \rho_i^{\mathrm{per}}}{\partial \rho_j} > 0,
\quad i,j \in \{1,2\}.
\]

\paragraph{Conclusion.}

Both $\rho_1^{\mathrm{per}}$ and $\rho_2^{\mathrm{per}}$ are strictly
increasing in $\rho_1$ and $\rho_2$, and hence Property~1 holds in the
2-pipe regime under the considered parameter setting.

\subsection{Proof of Property 2 in the 2-pipe regime}

We verify that the perceived densities of the two classes deviate from
the total density with opposite signs under the 2-pipe equilibrium.

\paragraph{Step 1: Basic relation.}

Under the 2-pipe equilibrium, the perceived densities are given by
\begin{equation}
\rho_i^{\mathrm{per}}=\frac{\rho_i}{p_i}, \qquad p_1+p_2=1.
\end{equation}

Let $\rho_{\mathrm{tot}}=\rho_1+\rho_2$. Then, we have
\begin{equation}
\rho_i^{\mathrm{per}}-\rho_{\mathrm{tot}}
=
\frac{\rho_i}{p_i} - (\rho_1+\rho_2)
=
\frac{1}{p_i}(p_j\rho_i - p_i\rho_j),
\end{equation}
and similarly,
\begin{equation}
\rho_j^{\mathrm{per}}-\rho_{\mathrm{tot}}
=
\frac{1}{p_j}(p_i\rho_j - p_j\rho_i).
\end{equation}

\paragraph{Step 2: Sign structure.}

Taking the product of the two deviations yields
\begin{equation}
\left(\rho_1^{\mathrm{per}}-\rho_{\mathrm{tot}}\right)
\left(\rho_2^{\mathrm{per}}-\rho_{\mathrm{tot}}\right)
=
-\frac{(p_2\rho_1 - p_1\rho_2)^2}{p_1 p_2}.
\end{equation}

Since $p_1,p_2>0$ and $(p_2\rho_1 - p_1\rho_2)^2 \ge 0$, it follows that
\begin{equation}
\left(\rho_1^{\mathrm{per}}-\rho_{\mathrm{tot}}\right)
\left(\rho_2^{\mathrm{per}}-\rho_{\mathrm{tot}}\right) < 0.
\end{equation}

\paragraph{Conclusion.}

Therefore, the deviations $\rho_1^{\mathrm{per}}-\rho_{\mathrm{tot}}$
and $\rho_2^{\mathrm{per}}-\rho_{\mathrm{tot}}$ necessarily have opposite
signs, and Property~2 is satisfied in the 2-pipe regime.

\subsection{Proof of Property 3 in the 2-pipe regime}

We analyze the sensitivity of the friction terms with respect to their
own densities under the parameter setting
$a_{11}>a_{12}>a_{21}=a_{22}=1$.

\paragraph{Step 1: Definitions.}

By definition,
\begin{align}
\rho_{21}^{\mathrm{fric}}
&=
\rho_1^{\mathrm{per}}-\rho_1,
\label{eq:rho21fric}
\\
\rho_{12}^{\mathrm{fric}}
&=
\rho_2^{\mathrm{per}}-\rho_2.
\label{eq:rho12fric}
\end{align}

Substituting the perceived-density expressions and simplifying under
$a_{21}=a_{22}=1$, we obtain
\begin{align}
\rho_{21}^{\mathrm{fric}}
&= \frac{\left[ a_{11} a_{12} + (1 - \lambda)(a_{11} - a_{12}) \right] \rho_1 \rho_2 + a_{11} a_{12} \rho_2^2}{a_{12} \rho_1 + \left[ a_{12} + \lambda(a_{11} - a_{12}) \right] \rho_2},
\label{eq:rho21fric_case1}
\\[6pt]
\rho_{12}^{\mathrm{fric}}
&=\frac{a_{12}\rho_1^2 + [a_{12} + \lambda(a_{11}-a_{12})]\rho_1\rho_2}{[a_{11}a_{12}+(1-\lambda)(a_{11}-a_{12})]\rho_1 + a_{11}a_{12}\rho_2}.
\label{eq:rho12fric_case1}
\end{align}

\paragraph{Step 2: Derivatives.}

Taking partial derivatives, we obtain
\begin{equation}
\frac{\partial \rho_{21}^{\mathrm{fric}}}{\partial \rho_2}
=
\frac{a_{12} \left( \left[ a_{11} a_{12} + (1 - \lambda)(a_{11} - a_{12}) \right] \rho_1^2 + 2 a_{11} a_{12} \rho_1 \rho_2 + a_{11} \left[ a_{12} + \lambda (a_{11} - a_{12}) \right] \rho_2^2 \right)}{\left[ a_{12} \rho_1 + \left[ a_{12} + \lambda (a_{11} - a_{12}) \right] \rho_2 \right]^2},
\label{eq:drho21fric_drho2_case1}
\end{equation}

\begin{equation}
\frac{\partial \rho_{12}^{\mathrm{fric}}}{\partial \rho_1}
=
\frac{a_{12} \left[ a_{11} a_{12} + (1 - \lambda)(a_{11} - a_{12}) \right] \rho_1^2 + 2 a_{11} a_{12}^2 \rho_1 \rho_2 + a_{11} a_{12} \left[ a_{12} + \lambda (a_{11} - a_{12}) \right] \rho_2^2}{\left( \left[ a_{11} a_{12} + (1 - \lambda)(a_{11} - a_{12}) \right] \rho_1 + a_{11} a_{12} \rho_2 \right)^2}.
\label{eq:drho12fric_drho1_case1}
\end{equation}

\paragraph{Step 3: Deviation from unity.}

Define
\begin{equation}
f_1 = \frac{\partial \rho_{12}^{\mathrm{fric}}}{\partial \rho_1} - 1,
\qquad
f_2 = \frac{\partial \rho_{21}^{\mathrm{fric}}}{\partial \rho_2} - 1.
\end{equation}

After algebraic simplification, we obtain
\begin{equation}
\begin{aligned}
f_1
&=
\frac{
\begin{aligned}[t]
&
-\Bigl[
a_{12}(a_{11}-1)
+(1-\lambda)(a_{11}-a_{12})
\Bigr]
\Bigl(
\bigl[
a_{11}a_{12}
+(1-\lambda)(a_{11}-a_{12})
\bigr]\rho_1^2
+2a_{11}a_{12}\rho_1\rho_2
\Bigr)
\\
&\qquad
-a_{11}a_{12}
\Bigl[
a_{12}(a_{11}-1)
-\lambda(a_{11}-a_{12})
\Bigr]\rho_2^2
\end{aligned}
}{
\Bigl(
\bigl[
a_{11}a_{12}
+(1-\lambda)(a_{11}-a_{12})
\bigr]\rho_1
+a_{11}a_{12}\rho_2
\Bigr)^2
}.
\end{aligned}
\end{equation}

\begin{equation}
\begin{aligned}
f_2
&=
\frac{
\begin{aligned}[t]
a_{12}
\Bigl[
a_{12}(a_{11}-1)
+(1-\lambda)(a_{11}-a_{12})
\Bigr]\rho_1^2
\\
\qquad
+\Bigl[
a_{12}(a_{11}-1)
-\lambda(a_{11}-a_{12})
\Bigr]
\Bigl(
2a_{12}\rho_1\rho_2
+[a_{12}+\lambda(a_{11}-a_{12})]\rho_2^2
\Bigr)
\end{aligned}
}{
\Bigl(
a_{12}\rho_1
+[a_{12}+\lambda(a_{11}-a_{12})]\rho_2
\Bigr)^2
}.
\end{aligned}
\end{equation}
\paragraph{Step 4: Reduction via ratio.}

Let $r=\rho_1/\rho_2>0$. Then $f_1$ and $f_2$ can be expressed as rational
functions in $r$, whose numerators are quadratic polynomials:
\begin{equation}
Q_\alpha(r)=\alpha_2 r^2+\alpha_1 r+\alpha_0,
\qquad
Q_\beta(r)=\beta_2 r^2+\beta_1 r+\beta_0.
\end{equation}

The coefficients of $Q_\alpha$ are
\begin{align}
\alpha_2&=- \left[ a_{12}(a_{11} - 1) + (1 - \lambda)(a_{11} - a_{12}) \right] \left[ a_{11} a_{12} + (1 - \lambda)(a_{11} - a_{12}) \right],\\
\alpha_1&=- 2 a_{11} a_{12}\left[ a_{12}(a_{11} - 1) + (1 - \lambda)(a_{11} - a_{12}) \right],\\
\alpha_0&=- a_{11} a_{12} \left[ a_{12}(a_{11} - 1) - \lambda(a_{11} - a_{12}) \right].
\end{align}

Under $0<\lambda<1$ and $a_{11}>a_{12}>1$, it follows that
\begin{equation}
\alpha_2<0,\qquad \alpha_1<0,\qquad \alpha_0<0,
\end{equation}
and hence $Q_\alpha(r)<0$ for all $r>0$.

Similarly, the coefficients of $Q_\beta$ are
\begin{align}
\beta_2&=a_{12} \left[ a_{12}(a_{11} - 1) + (1 - \lambda)(a_{11} - a_{12}) \right],\\
\beta_1&=2 a_{12}\left[ a_{12}(a_{11} - 1) - \lambda(a_{11} - a_{12}) \right],\\
\beta_0&=\left[ a_{12}(a_{11} - 1) - \lambda(a_{11} - a_{12}) \right] \left[a_{12} + \lambda(a_{11} - a_{12})\right].
\end{align}

Under the same conditions, we have
\begin{equation}
\beta_2>0,\qquad \beta_1>0,\qquad \beta_0>0,
\end{equation}
and hence $Q_\beta(r)>0$ for all $r>0$.

\paragraph{Conclusion.}

Therefore, $f_1<0$ and $f_2>0$ for all $\rho_1,\rho_2>0$, which implies
\begin{equation}
\frac{\partial \rho_{12}^{\mathrm{fric}}}{\partial \rho_1} < 1,
\qquad
\frac{\partial \rho_{21}^{\mathrm{fric}}}{\partial \rho_2} > 1.
\end{equation}
Hence, the two sensitivities deviate from unity in opposite directions,
and Property~3 is satisfied.

\section{Detailed analysis for the fully congested regime of the Levin--Boyles (2016) / Shi--Li (2021) model}

In this appendix, we provide the detailed derivations for the property diagnosis in the fully congested regime of the Levin--Boyles / Shi--Li model. Throughout the analysis, we consider the admissible density domain
\[
0<\rho_i,\rho_j<\frac{1}{\ell},
\qquad
\rho_i+\rho_j<\frac{1}{\ell},
\]
and assume $\Delta t_i,\Delta t_j>0$ with $\Delta t_i\neq\Delta t_j$.

\subsection*{Property 1}

In the fully congested regime, the perceived density of class $i$ is
\begin{equation}
\rho_i^{\mathrm{per}}
=
\frac{\rho_i\Delta t_i+\rho_j\Delta t_j}
{\Delta t_i+\rho_j\ell(\Delta t_j-\Delta t_i)}.
\label{eq:LB_appendix_rhoi_per}
\end{equation}

Differentiating \eqref{eq:LB_appendix_rhoi_per} with respect to $\rho_i$ yields
\begin{equation}
\frac{\partial \rho_i^{\mathrm{per}}}{\partial \rho_i}
=
\frac{\Delta t_i}
{\Delta t_i+(\Delta t_j-\Delta t_i)\ell\rho_j}.
\label{eq:LB_appendix_prop1_dri}
\end{equation}
We now verify that the denominator is always positive.

If $\Delta t_j>\Delta t_i$, then $\Delta t_j-\Delta t_i>0$, and hence
\[
\Delta t_i+(\Delta t_j-\Delta t_i)\ell\rho_j>0.
\]
If $\Delta t_j<\Delta t_i$, then using $\rho_j<1/\ell$ we obtain
\[
\Delta t_i+(\Delta t_j-\Delta t_i)\ell\rho_j
>
\Delta t_i+(\Delta t_j-\Delta t_i)
=
\Delta t_j>0.
\]
Therefore,
\begin{equation}
\frac{\partial \rho_i^{\mathrm{per}}}{\partial \rho_i}>0.
\end{equation}

Next, differentiating \eqref{eq:LB_appendix_rhoi_per} with respect to $\rho_j$ gives
\begin{equation}
\frac{\partial \rho_i^{\mathrm{per}}}{\partial \rho_j}
=
\frac{\Delta t_i\left[\Delta t_j-(\Delta t_j-\Delta t_i)\ell\rho_i\right]}
{\left[\Delta t_i+(\Delta t_j-\Delta t_i)\ell\rho_j\right]^2}.
\label{eq:LB_appendix_prop1_drj}
\end{equation}
The denominator is strictly positive. For the numerator, if $\Delta t_j>\Delta t_i$, then
\[
\Delta t_j-(\Delta t_j-\Delta t_i)\ell\rho_i
>
\Delta t_j-(\Delta t_j-\Delta t_i)
=
\Delta t_i>0,
\]
where we used $\rho_i<1/\ell$. If $\Delta t_j<\Delta t_i$, then
\[
\Delta t_j-(\Delta t_j-\Delta t_i)\ell\rho_i
=
\Delta t_j+(\Delta t_i-\Delta t_j)\ell\rho_i
>0.
\]
Hence,
\begin{equation}
\frac{\partial \rho_i^{\mathrm{per}}}{\partial \rho_j}>0.
\end{equation}

By symmetry, the same conclusions hold for $\rho_j^{\mathrm{per}}$. Therefore, Property~1 is satisfied in the fully congested regime.

\subsection*{Property 2}

Using $\rho_{\mathrm{total}}=\rho_i+\rho_j$, we have
\begin{equation}
\rho_i^{\mathrm{per}}-\rho_{\mathrm{total}}
=
\frac{(\Delta t_j-\Delta t_i)\rho_j\left[1-\ell(\rho_i+\rho_j)\right]}
{\Delta t_i+\rho_j\ell(\Delta t_j-\Delta t_i)},
\label{eq:LB_appendix_prop2_i}
\end{equation}
and, by symmetry,
\begin{equation}
\rho_j^{\mathrm{per}}-\rho_{\mathrm{total}}
=
\frac{(\Delta t_i-\Delta t_j)\rho_i\left[1-\ell(\rho_i+\rho_j)\right]}
{\Delta t_j+\rho_i\ell(\Delta t_i-\Delta t_j)}.
\label{eq:LB_appendix_prop2_j}
\end{equation}

We first verify that both denominators are positive. For the first denominator, if $\Delta t_j>\Delta t_i$, then
\[
\Delta t_i+\rho_j\ell(\Delta t_j-\Delta t_i)>0.
\]
If $\Delta t_j<\Delta t_i$, then using $\rho_j<1/\ell$,
\[
\Delta t_i+\rho_j\ell(\Delta t_j-\Delta t_i)
>
\Delta t_i+(\Delta t_j-\Delta t_i)
=
\Delta t_j>0.
\]
Thus the first denominator is always positive. By the same argument,
\[
\Delta t_j+\rho_i\ell(\Delta t_i-\Delta t_j)>0.
\]

Multiplying \eqref{eq:LB_appendix_prop2_i} and \eqref{eq:LB_appendix_prop2_j} yields
\begin{equation}
(\rho_i^{\mathrm{per}}-\rho_{\mathrm{total}})
(\rho_j^{\mathrm{per}}-\rho_{\mathrm{total}})
=
-\frac{(\Delta t_j-\Delta t_i)^2\rho_i\rho_j\left[1-\ell(\rho_i+\rho_j)\right]^2}
{\left[\Delta t_i+\rho_j\ell(\Delta t_j-\Delta t_i)\right]
\left[\Delta t_j+\rho_i\ell(\Delta t_i-\Delta t_j)\right]}.
\label{eq:LB_appendix_prop2_product}
\end{equation}

On the admissible domain, the numerator is nonnegative and the denominator is strictly positive. Therefore,
\begin{equation}
(\rho_i^{\mathrm{per}}-\rho_{\mathrm{total}})
(\rho_j^{\mathrm{per}}-\rho_{\mathrm{total}})<0,
\end{equation}
which verifies Property~2.

\subsection*{Property 3}

From the decomposition relation
\[
\rho_i^{\mathrm{per}}=\rho_i+\rho_{ji}^{\mathrm{fric}},
\]
we obtain
\begin{equation}
\rho_{ji}^{\mathrm{fric}}
=
\frac{\rho_j\Delta t_j-(\Delta t_j-\Delta t_i)\ell\rho_i\rho_j}
{\Delta t_i+\rho_j\ell(\Delta t_j-\Delta t_i)}.
\label{eq:LB_appendix_fric}
\end{equation}
Differentiating \eqref{eq:LB_appendix_fric} with respect to $\rho_j$ gives
\begin{equation}
\frac{\partial \rho_{ji}^{\mathrm{fric}}}{\partial \rho_j}
=
\frac{\Delta t_i\left[\Delta t_j-(\Delta t_j-\Delta t_i)\ell\rho_i\right]}
{\left[\Delta t_i+(\Delta t_j-\Delta t_i)\ell\rho_j\right]^2}.
\label{eq:LB_appendix_fric_derivative}
\end{equation}

To compare this coefficient with~$1$, we rewrite
\begin{equation}
1-\frac{\partial \rho_{ji}^{\mathrm{fric}}}{\partial \rho_j}
=
\frac{(\Delta t_j-\Delta t_i)\,f(\rho_j)}
{\left[\Delta t_i+(\Delta t_j-\Delta t_i)\ell\rho_j\right]^2},
\label{eq:LB_appendix_one_minus}
\end{equation}
where
\begin{equation}
f(\rho_j)
=
(\Delta t_j-\Delta t_i)\ell^2\rho_j^2
+2\Delta t_i\ell\rho_j
+\Delta t_i(\ell\rho_i-1).
\label{eq:LB_appendix_quadratic}
\end{equation}
Since the denominator in \eqref{eq:LB_appendix_one_minus} is strictly positive, the sign of
\[
1-\frac{\partial \rho_{ji}^{\mathrm{fric}}}{\partial \rho_j}
\]
is determined by the sign of $(\Delta t_j-\Delta t_i)f(\rho_j)$.

We next analyze the quadratic function $f(\rho_j)$. First,
\begin{equation}
f(0)=\Delta t_i(\ell\rho_i-1)<0,
\label{eq:LB_appendix_f0}
\end{equation}
because $0<\rho_i<1/\ell$. Second,
\begin{align}
f\!\left(\frac{1}{\ell}\right)
&=
(\Delta t_j-\Delta t_i)
+2\Delta t_i
+\Delta t_i(\ell\rho_i-1) \notag\\
&=
\Delta t_j+\Delta t_i\ell\rho_i
>0.
\label{eq:LB_appendix_f1}
\end{align}
Hence, by continuity, $f(\rho_j)$ has at least one root in the interval $(0,1/\ell)$.

\paragraph{Case 1: $\Delta t_j>\Delta t_i$.}
In this case, the coefficient of $\rho_j^2$ in \eqref{eq:LB_appendix_quadratic} is positive, so $f$ is an upward-opening parabola. Since
\[
f(0)<0
\qquad\text{and}\qquad
f\!\left(\frac{1}{\ell}\right)>0,
\]
there exists a unique positive root
\[
x_1\in\left(0,\frac{1}{\ell}\right).
\]
Moreover, because
\[
\frac{\Delta t_i(\ell\rho_i-1)}{(\Delta t_j-\Delta t_i)\ell^2}<0,
\]
the product of the two roots is negative, so the other root is negative. Therefore,
\[
f(\rho_j)<0 \quad \text{for } 0<\rho_j<x_1,
\qquad
f(\rho_j)>0 \quad \text{for } x_1<\rho_j<\frac{1}{\ell}.
\]
Since $\Delta t_j-\Delta t_i>0$, equation \eqref{eq:LB_appendix_one_minus} implies
\[
1-\frac{\partial \rho_{ji}^{\mathrm{fric}}}{\partial \rho_j}<0
\quad \text{for } 0<\rho_j<x_1,
\qquad
1-\frac{\partial \rho_{ji}^{\mathrm{fric}}}{\partial \rho_j}>0
\quad \text{for } x_1<\rho_j<\frac{1}{\ell}.
\]
Equivalently,
\begin{equation}
\frac{\partial \rho_{ji}^{\mathrm{fric}}}{\partial \rho_j}>1
\quad \text{for } 0<\rho_j<x_1,
\qquad
\frac{\partial \rho_{ji}^{\mathrm{fric}}}{\partial \rho_j}<1
\quad \text{for } x_1<\rho_j<\frac{1}{\ell}.
\label{eq:LB_appendix_case1}
\end{equation}
Thus, when $\Delta t_j>\Delta t_i$, the conversion coefficient crosses unity from above to below within the admissible domain.

\paragraph{Case 2: $\Delta t_j<\Delta t_i$.}
In this case, the coefficient of $\rho_j^2$ in \eqref{eq:LB_appendix_quadratic} is negative, so $f$ is a downward-opening parabola. Again,
\[
f(0)<0
\qquad\text{and}\qquad
f\!\left(\frac{1}{\ell}\right)>0,
\]
so there exists a root
\[
x_1\in\left(0,\frac{1}{\ell}\right).
\]
Because the parabola opens downward and is positive at $\rho_j=1/\ell$, there must be a second root
\[
x_2>\frac{1}{\ell}.
\]
Hence,
\[
f(\rho_j)<0 \quad \text{for } 0<\rho_j<x_1,
\qquad
f(\rho_j)>0 \quad \text{for } x_1<\rho_j<\frac{1}{\ell}.
\]
Since now $\Delta t_j-\Delta t_i<0$, equation \eqref{eq:LB_appendix_one_minus} reverses the sign, and we obtain
\[
1-\frac{\partial \rho_{ji}^{\mathrm{fric}}}{\partial \rho_j}>0
\quad \text{for } 0<\rho_j<x_1,
\qquad
1-\frac{\partial \rho_{ji}^{\mathrm{fric}}}{\partial \rho_j}<0
\quad \text{for } x_1<\rho_j<\frac{1}{\ell}.
\]
Equivalently,
\begin{equation}
\frac{\partial \rho_{ji}^{\mathrm{fric}}}{\partial \rho_j}<1
\quad \text{for } 0<\rho_j<x_1,
\qquad
\frac{\partial \rho_{ji}^{\mathrm{fric}}}{\partial \rho_j}>1
\quad \text{for } x_1<\rho_j<\frac{1}{\ell}.
\label{eq:LB_appendix_case2}
\end{equation}
Thus, when $\Delta t_j<\Delta t_i$, the conversion coefficient crosses unity from below to above within the admissible domain.

Combining \eqref{eq:LB_appendix_case1} and \eqref{eq:LB_appendix_case2}, we conclude that
\[
\frac{\partial \rho_{ji}^{\mathrm{fric}}}{\partial \rho_j}
\]
can be either greater than or less than~$1$, depending on the traffic state. Therefore, Property~3 is not satisfied globally in the fully congested regime.

\end{document}